\documentclass[fleqn,usenatbib]{mnras}

\usepackage{newtxtext,newtxmath}
\usepackage[T1]{fontenc}

\DeclareRobustCommand{\VAN}[3]{#2}
\let\VANthebibliography\thebibliography
\def\thebibliography{\DeclareRobustCommand{\VAN}[3]{##3}\VANthebibliography}

\usepackage{graphicx}	% Including figure files
\usepackage{amsmath}	% Advanced maths commands

\title[General relativistic effects on the orbit of S301]{General relativistic effects on the orbit of S301 near Sgr A* and
challenges in tests of black hole “no-hair” theorem}

\author[P.C Lalremruati]{
P.C Lalremruati,$^{1}$\thanks{E-mail: pcremruati905@gmail.com}
Sanjeev Kalita,$^{2}$
Pranjali Bhattacharjee$^{2}$,
N Malsawmtluangi,$^{1}$
Zodinmawia$^{3}$
\\
$^{1}$Department of Physics, Govt. Kolasib College, Kolasib, Mizoram 796081, India\\
$^{2}$Department of Physics, Gauhati University, Gopinath Bordoloi Nagar, 781014, India\\
$^{3}$Department of Physics, Mizoram University, Tanhril, Aizawl, Mizoram 796004, India
}

\date{Accepted XXX. Received YYY; in original form ZZZ}

\pubyear{2015}

\begin{document}
\label{firstpage}
\pagerange{\pageref{firstpage}--\pageref{lastpage}}
\maketitle

\begin{abstract}
Astronomical test of black hole “no-hair” theorem provides naïve opportunity to investigate the nature of gravity. In this work, we study possibilities and challenges in testing the "no-hair" theorem through the newly discovered star S301 having a highly eccentric and compact orbit around the Galactic Centre black hole. We calculate the Schwarzschild, Lense–Thirring (LT) apsidal and nodal, and quadrupole-induced precession and then compute perturbations in extraction of black hole spin. A disk of unknown mass may contaminate the general relativistic nodal precession. A joint analysis of S301 with the stars S2, S38 and S55 shows that the relativistic spin signal can be extracted if there is a Mestel disk instead of a uniform disk. We forecast that detectors with 10$\mu$as astrometric accuracy will be able to extract spin with at least 4$\sigma$ detection significance within a decade. In testing the black hole “no - hair” theorem, we report the following (a) Non-self-annihilating dark matter is likely to contaminate the LT and quadrupole signals (b) dark mass in the range of few tens of thousands of solar masses down to Primordial Black Hole mass scales contribute fractional quadrupole of $10^{-5}$ - 1, (c) deviation from Kerr geometry interferes with extraction of quadrupole moment of the black hole and (d) tidal charge induced by extra dimensions of space can mimic the effect of black hole spin.  We inform that high-precision astrometry together with careful modelling of environmental and spacetime physics will be essential for testing the black hole “no-hair” theorem through S301.  
\end{abstract}


%%%%%%%%%%%%%%%%%%%%%%%%%%%%%%%%%%%%%%%%%%%%%%%%%%

%%%%%%%%%%%%%%%%% BODY OF PAPER %%%%%%%%%%%%%%%%%%

\section{Introduction}

Black holes are a generic prediction of Einstein’s equations of General Relativity (GR). They provide extreme astrophysical environments for testing the theory of gravity and its alternatives. The external gravitational field of a black hole is governed uniquely by mass, spin and charge. For astrophysical black holes, only mass and spin uniquely determine the exterior geometry of spacetime. Higher-order multipole moments of spacetime, such as the quadrupole, are expressed in terms of these two degrees of freedom. This is the famous black hole “no - hair” theorem  \citep{Israel1967, Carter1971, Hawking1972}. All astrophysical black holes are described by the Kerr metric – the exact stationary, axisymmetric and vacuum solutions of Einstein’s equations. This is the Kerr hypothesis. However, the spin of Kerr black holes is poorly constrained \citep{El_Dayem2026}. The main reason is that accretion onto stellar-mass black holes, which depends on spin, incorporates additional physics and hence does not provide one with a clean measurement of spin. In addition, the observable effect of the spin of a black hole (the Kerr metric) on spacetime falls with distance as $1/r^3$, whereas the pure Newtonian gravitational potential survives at long distances by falling as 1/r. Measurement of mass, spin and quadrupole moment of a black hole is essential for testing the “no-hair” theorem and understanding spacetime geometry near these objects.

The massive black hole residing at the centre of our Galaxy, known as Sgr A*, is a naïve probe of spacetime geometry and black hole physics. Sitting at a distance of 8.3kpc from the Earth, the black hole of mass $M_{BH}$ = 4.25×$10^6M_{\odot}$ is being routinely used to study the central region of our Galaxy and gravitational physics. The Keck telescope discovered several stars orbiting the Galactic Centre (GC) black hole and enabled astronomers to estimate the mass and distance to this black hole. Near-infrared interferometry realised by the GRAVITY interferometer on the Very Large Telescope enabled astronomers to test general relativistic effects near the black hole \citep{GRAVITY_Collaboration2018, GRAVITY_Collaboration2020}. There are dozens of stars orbiting the GC black hole. The ones with high eccentricity and compact orbits are realised to be naïve probes of spacetime around the hole. The main general relativistic effect on the orbit of a star around the hole is the pericentre shift. The contributions are the Schwarzschild pericentre advance, Lense-Thirring (LT) precession (spin/frame dragging effect) and the quadrupole-induced precession. They vary with size of the semi-latus rectum ($p$) as $1/p$, 1/$p^{3/2}$ and 1/$p^2$ respectively \citep{Will2008}. Here $p$ = $a$(1 - $e^2$), $a$ and $e$ being the semi - major axis and eccentricity of the orbits, respectively. Frame dragging and quadrupole precession of the orbits are small corrections to Schwarzschild precession unless an orbit is highly eccentric and compact. The astrometric and spectroscopic tracking of the orbit of the star S2 with a 15.6years orbit having a semi - major axis of 964 au has been found to be helpful in detecting the Schwarzschild pericentre shift of the orbit up to the 1st-order Post-Newtonian limit \citep{GRAVITY_Collaboration2020}. The pericentre point of the elliptical orbit of the star advanced by 12$^{\prime}$ when the star passed through its pericentre in 2018. This has confirmed that the star has moved in a Schwarzschild geometry near the black hole. The GRAVITY instrument was also able to detect the gravitational redshift of light emitted by the star \citep{GRAVITY_Collaboration2018}. These are important tests of GR carried out beyond our solar system and in a new gravitational environment. At the pericentre distance ($r_p$) of S2, which is 120au, the spacetime metric amplitude $GM_{BH}/c^2r_p$ is around 170 times larger than the one encountered near the Sun ($GM_{\odot}/c^2R_{\odot}$). Measurement of the pericentre advance of S2 has also been used to estimate the Eddington-Robertson PPN parameters ($\gamma, \beta$ ) which determine theory-agnostic parametric departure from the Schwarzschild spacetime geometry. It showed that stellar orbits near the GC black hole carry potential for understanding spacetime geometry and possible deviation from GR.

The black hole “no - hair” theorem is stated by the relation \citep{Johannsen2016}, $Q_2 $ $\propto$ -$\chi^{2}$ where $\chi$ = Jc/G$M_{BH}^2$  is the dimensionless spin parameter, with J being the angular momentum of the black hole and $Q_2$ being the quadrupole moment. A violation of the above relation has serious consequences. Either GR is violated, or the black holes are not described by the Kerr metric. Horizon-scale radio imaging of the supermassive M87* black hole and the GC black hole performed by the Event Horizon Telescope (EHT)\citep{The_Event_Horizon_Telescope_Collaboration2019, Event_Horizon_Telescope_Collaboration2022} is expected to provide a clean test of the “no-hair” theorem \citep{Johannsen2010, Johannsen2012, Psaltis2016}. The size of the black hole shadows is almost independent of the black hole spin. It can be used as a null test of the Kerr hypothesis. However, the distortion of the shape of the shadows is sensitive to the spacetime quadrupole moment and can be employed to test the “no-hair” theorem \citep{Johannsen2010, Medeiros2020}. A measurement of the spin of the GC black hole through compact and high-eccentricity stellar orbits, therefore, provides a prior tool for testing the “no - hair” theorem.

Clifford Will \citep{Will2008} forecasted the possibility of testing the “no - hair” theorem by using a class of stars with compact and high - eccentricity orbits around the GC black hole. He predicted that for orbits with periods of around fractions of a year and eccentricity $e$ $\sim$ 0.9, the astrometric size of quadrupolar precession of the orbits reaches 10 $\mu$as/yr. These stars are believed to be “no-hair” theorem stars as they can be used to test spacetime quadrupole and hence the “no-hair” theorem. It was also said that if the GC black hole has descent spin, $\chi$ > 0.5, both the LT and quadrupole precession will be experienced by these stars. Will also cautioned us against perturbing effects which may spoil attempts at testing the “no-hair” theorem. There is an effect of possible dark matter distribution within the orbits of short-period stars on apparent angular momentum and quadrupole moment. A torus of dark mass \textit{$m_{DM}$} circulating the black hole at a distance R induces a correction to the quadrupole moment as
\begin{equation}
 Q_2 = Q_{2(Kerr)} (1+ \beta)
 \label{1}
 \end{equation}
where the correction factor is expressed as
\begin{figure}
    \centering
    \includegraphics[width=0.47\textwidth]{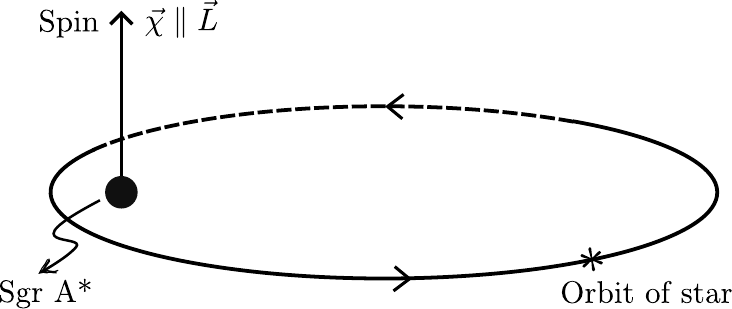}
       \caption{Black hole spin being parallel to orbital angular momentum $\vec{L}$.}
    \label{fig:1}
\end{figure}
\begin{equation}
\beta = \left(\frac{m_{DM}}{M_{BH}}\right)\left(\frac{Rc^2}{GM_{BH}}\right)\chi^{-2}
\label{2}
\end{equation}
Here, $Q_{2(Kerr)}$ = -$(G^2M^3_{BH}/c^4)$$\chi^2$ is the quadrupole moment of the black hole as predicted by the Kerr metric. The precession can also be additionally modified by tidal distortion of stars in close proximity to the black hole. Tidal distortion induces correction to in-plane precession by the factor \citep{Will2008}, $\left(1+\frac{3e^2}{2}+\frac{e^4}{8}\right)$$\left(\frac{1}{p^5}\right)$$\left(\frac{R_*^5}{m_{*}}\right)$where $R_*$ and $m_*$ are radius and mass of the star being considered. If the star is in the main-sequence phase, it implies that a massive star in a compact and high-eccentricity orbit is likely to experience tidal distortion and cause an appreciable correction to relativistic effects.

\citet{Zhang2015} and \citet{Yu2016} showed that the spin of the GC black hole can be constrained by astrometric and spectroscopic precision of 1-30$\mu$as and 0.1-10 km/ sec, respectively. However, for stars like S2, the capability of the GRAVITY instrument has been found to be inadequate for spin measurement of the GC black hole. For stellar orbits to be sensitive to the spin of the black hole, the basic criterion is to have a small pericentre distance $r_p$ = $a(1-e)$. The time scale of spin precession $T_{spin}$ is calculated from the relation,

\begin{equation}
T_{spin} = \frac{2 \pi P}{\delta\phi_{\chi}}
\label{3}
\end{equation}

Here $\delta\phi_{\chi}$ is the spin-induced precession, and P is the orbital period of the star, P = 2$ \pi$ $(a^3/GM_{BH})^{1/2}$. This is the apsidal precession of the LT effect along the pericentre direction and is different from the LT nodal precession caused by drifting of the orbital plane (see section~\ref{sec:2}). If the spin axis of the black hole is parallel to the orbital angular momentum of the stellar orbit (see Figure \ref{fig:1}), the LT apsidal precession angle is expressed as (\citet{Will2008, El_Dayem2026}; also see section~\ref{sec:2})

\begin{equation}
\delta\phi_{\chi} = 8 \pi \chi \left(\frac{GM_{BH}}{a(1 - e^2)c^2}\right)^{3/2}
\label{4}
\end{equation}

The time scale of spin-induced precession is, therefore,

\begin{equation}
T_{spin} = \left( \frac{P}{4\chi}\right)\left(\frac{GM_{BH}}{a(1 - e^2)c^2}\right)^{-3/2}
\label{5}
\end{equation}

\begin{figure*}
    \centering
    \includegraphics[width=0.49\textwidth]{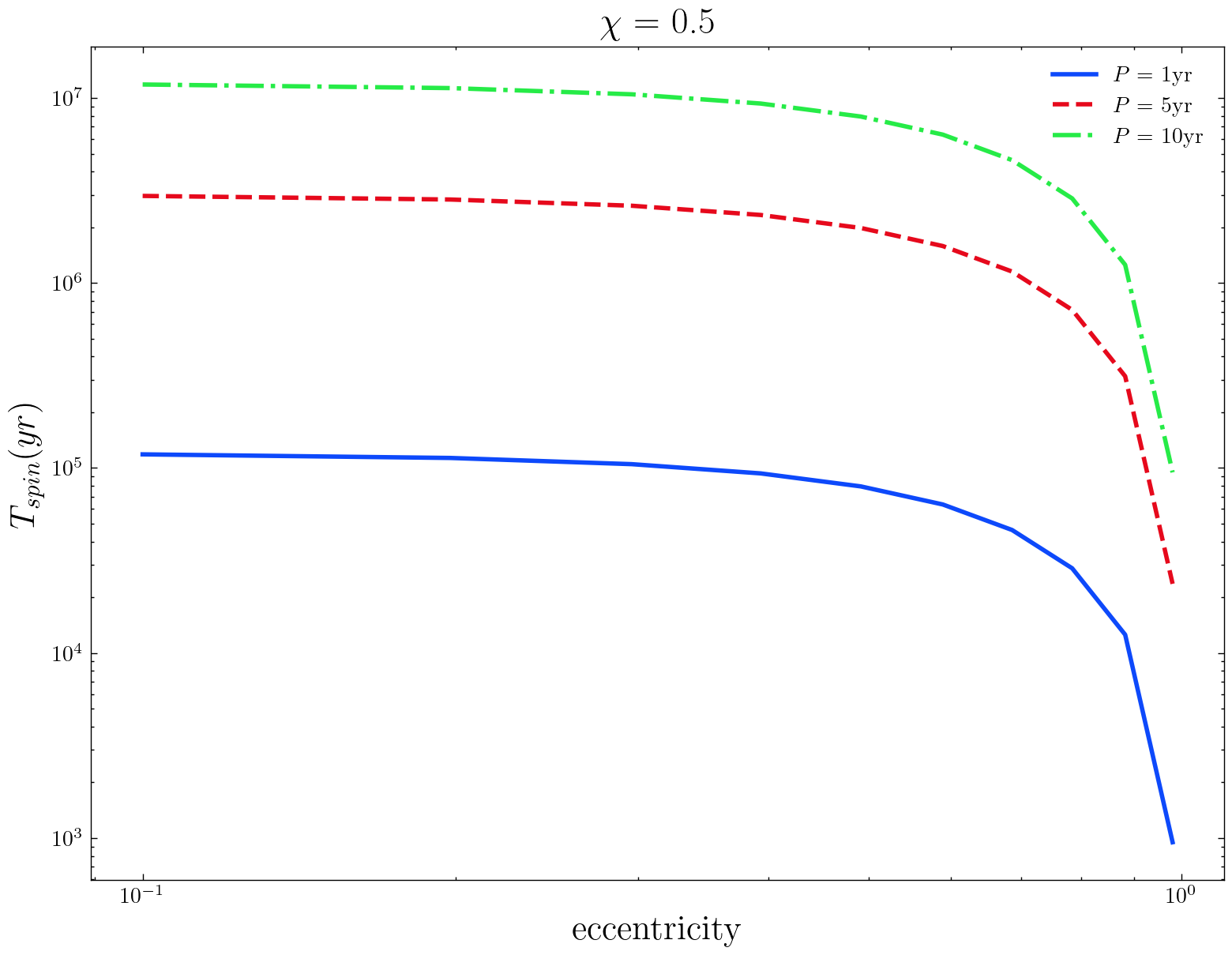}\hfill
    \includegraphics[width=0.49\textwidth]{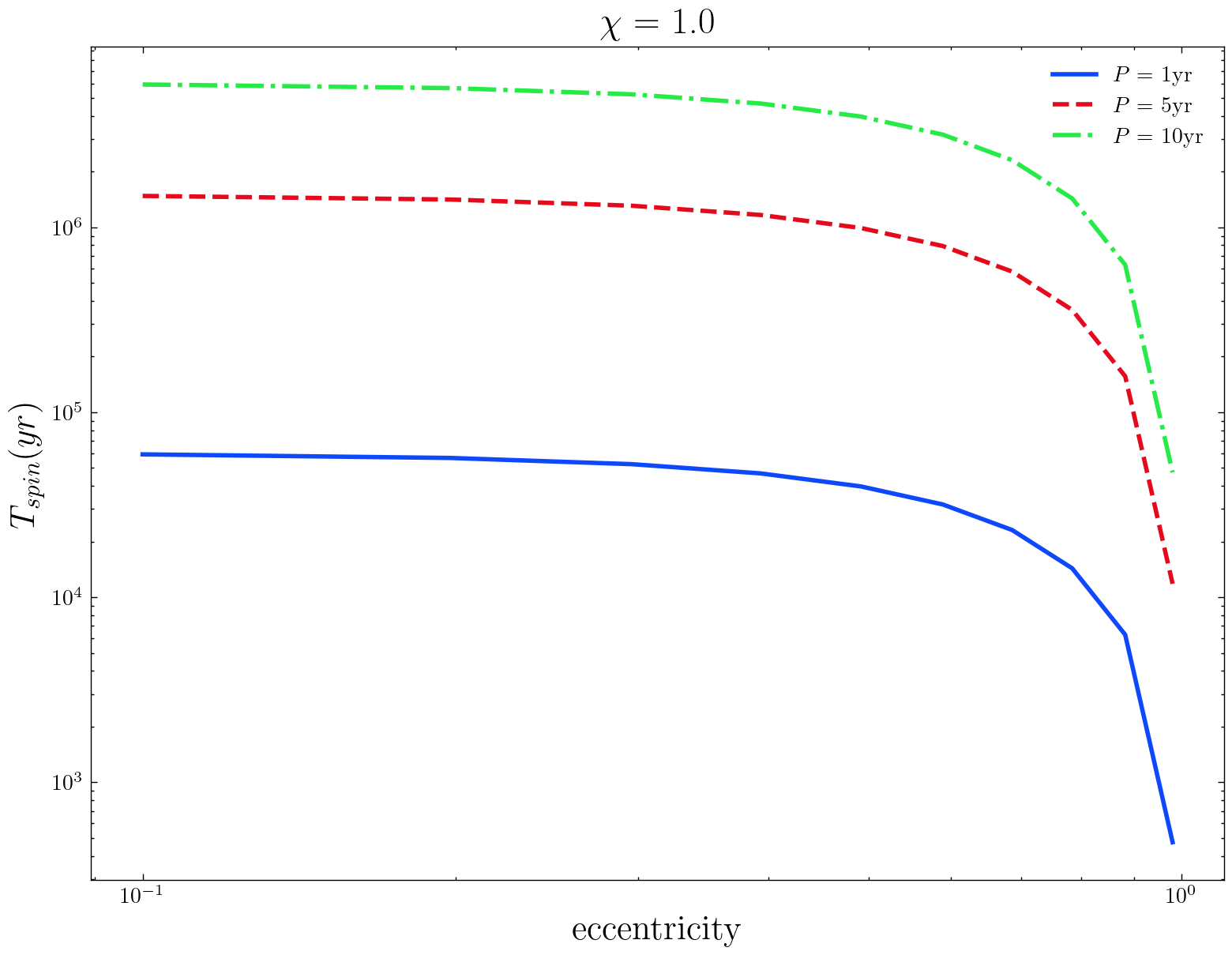}
    \caption {Timescale of spin-induced (LT apsidal) precession with respect to orbital
eccentricity for stellar orbits with periods of 1-10 years. The black hole spin values are chosen
as $\chi$ = 0.5 (left) and $\chi$= 1.0 (right).}
    \label{fig:2}
\end{figure*}

Figure~\ref{fig:2} shows the variation of LT apsidal precession time scale with orbital eccentricity for stars with periods of 1 year, 5 years and 10 years and black hole spin as $\chi$ = 0.5 and $\chi$ = 1.0. Orbits with large eccentricity and higher black hole spin reduce these time scales.

\begin{figure*}
    \centering
    \includegraphics[width=0.49\textwidth]{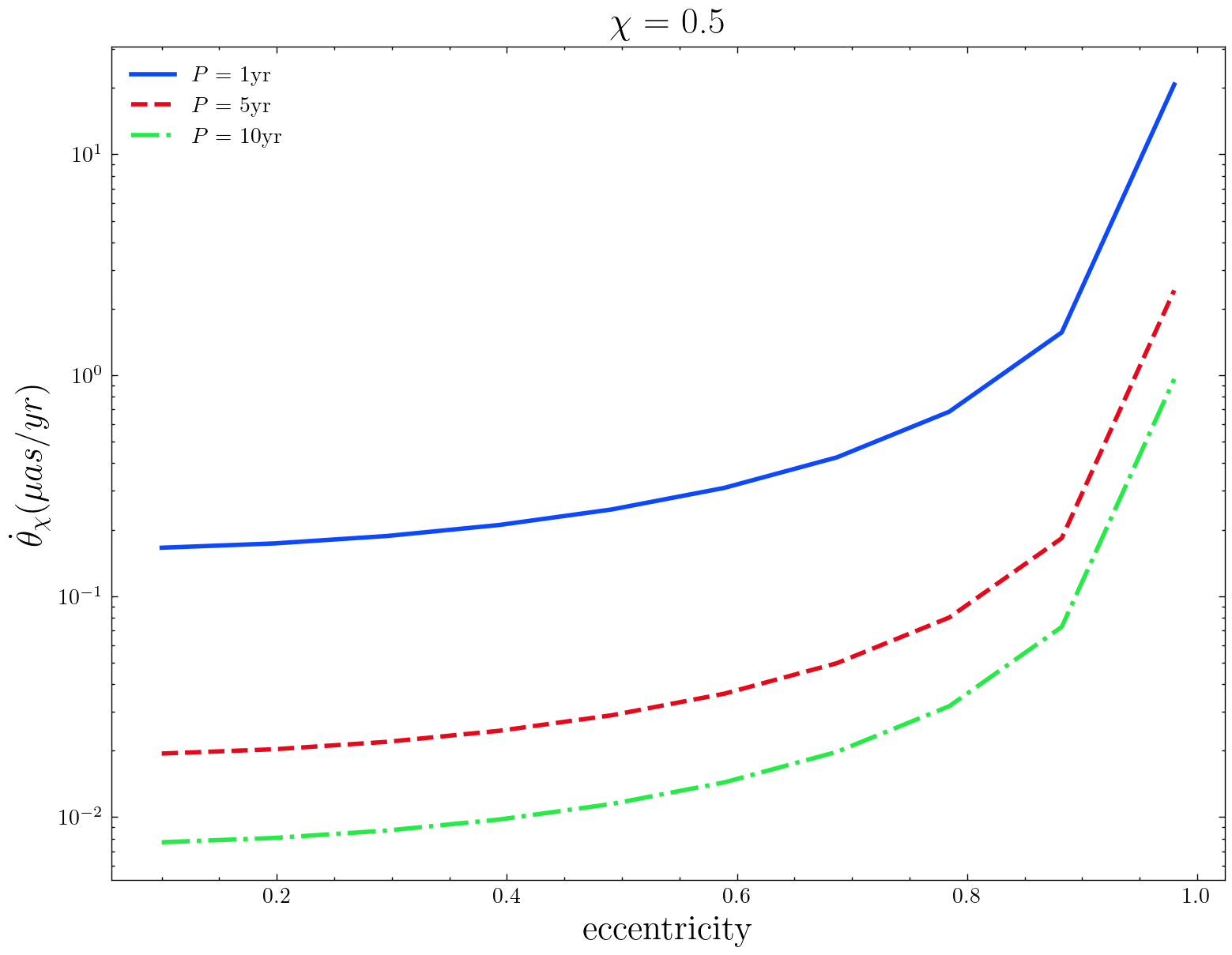}\hfill
    \includegraphics[width=0.49\textwidth]{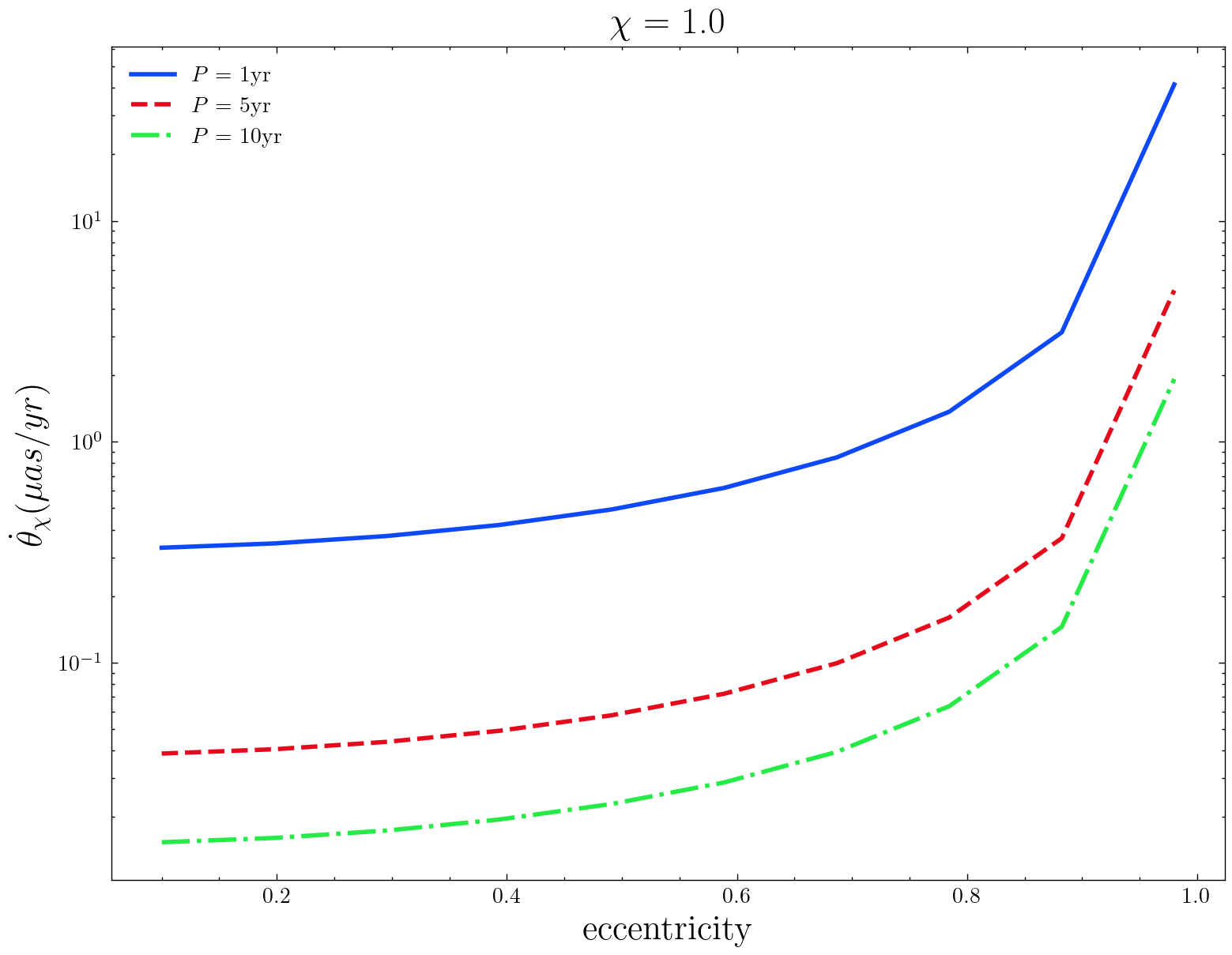}
    \caption{Rate of astrometric shift of the pericentre of stellar orbits due to LT apsidal precession
plotted with respect to orbital eccentricity. Orbital period is taken as 1-10 years. The black hole
spin values are chosen as $\chi$ = 0.5 (left) and $\chi$ = 1.0 (right).}
    \label{fig:3}
\end{figure*}

In Figure \ref{fig:3} we show the magnitude of the rate of astrometric shift of the pericentre on the sky due to the spin effect by assuming the orbital inclination with reference to the observer’s line of sight as $90^{\circ}$. This magnitude is given by

\begin{equation}
\dot\theta_{\chi} = 2 \pi T^{-1}_{spin}\left(\frac{a}{D}\right)
\label{6}
\end{equation}

Here $D$ is the distance to the GC black hole from Earth. The spin effect is observable in astrometric observations if $\dot\theta_{\chi}P$ $\ge$ $2\sigma_a$, where $\sigma_a$ is the astrometric accuracy of an instrument. For a black hole spin parameter $\chi$ = 0.5, stars with an orbital period of around 1year are eligible to experience the spin effect if they have an orbital eccentricity of around $e$= 0.98 and an instrument reaches astrometric accuracy of 10$\mu as$. However, for the same orbital eccentricity and with black hole spin $\chi$ = 1.0, stars with a period greater than 1year are also eligible to experience the black hole spin while one achieves an astrometric accuracy of around 10$\mu$as.

\citet{Waisberg2018} reported detectability of non-zero black hole spin as a function of orbital parameters of the stars in an observing campaign of 4-10years with an astrometric accuracy of $\sigma_a$ = 10$\mu$as. For a given black hole spin, the significance of spin $\sigma$ was expressed as a function of campaign parameters and the orbital parameters ($\textit{a},e$). For high spin significance ($\sigma$ $\ge$ 5), an astrometric accuracy of around 10$\mu$as requires the following bound on this pair.

\begin{equation}
a(1-e^2)^{3/4} \le 300 R_s\left(\frac{T}{4yrs}\right)^{1/2}\left(\frac{N_{obs}}{120}\right)^{1/4}\left(\frac{10\mu as}{\sigma_a}\right)^{1/2}\left(\frac{\chi}{0.9}\right)^{1/2}
\label{7}
\end{equation}

Here $R_s$ is the Schwarzschild radius of the GC black hole (G$M_{BH}$/$c^2$ $\sim$ 0.08au). For an astrometric accuracy of around 100$\mu$as, the orbit has to be much closer for high spin detection significance. The above bound becomes

\begin{equation}
a(1-e^2)^{3/4} \le 100 R_s\left(\frac{T}{4yrs}\right)^{1/2}\left(\frac{N_{obs}}{120}\right)^{1/4}\left(\frac{10\mu as}{\sigma_a}\right)^{1/2}\left(\frac{\chi}{0.9}\right)^{1/2}
\label{8}
\end{equation}

In 2023, the GRAVITY interferometer imaged a star named S301. A total of 19 astrometric observations of the position of this star showed that it follows an elliptical orbit \citep{El_Dayem2026}. The best-fit orbit has a semimajor axis of 640au or 8000$R_s$ (33.6$\%$ smaller than the semimajor axis of S2), an orbital period of 8.7 years and an eccentricity of $\textit{e}$ = 0.9825. It is a faint main-sequence star of mass of $m_*$ $\sim$ 1.1-1.5$M_{\odot}$ and a radius of $R_*$ $\sim$ 1.4 - 1.6 $R_{\odot}$. The most recent pericentre passage of the star occurred in early 2023, when S301 approached the GC black hole to a distance of approximately 162$R_s$, corresponding to around 13au. At pericentre, the orbital velocity of the star reached  25,000 - 25,600$km/s$, or approximately 8.3 - 8.5$\%$ of the speed of light. The next pericentre passage of the star is expected to occur around 2032.

The Schwarzschild pericentre advance of the star is around $1.9^{\circ}$ per orbital period \citep{El_Dayem2026}. Therefore, in just 1566 years, the elliptical orbit of S301 completes one revolution in the sky. Due to the compactness and high eccentricity of the orbit, it is expected that this star's relativistic precession will be sensitive to the spin of the black hole \citep{El_Dayem2026}. The spin precession time scale of the orbit, calculated from equations (\ref{3}) and (\ref{4}), is around 72124 years and 36062 years for black hole spin $\chi$ = 0.5 and $\chi$ = 1.0, respectively. A compact orbit is also prone to tidal disruption. A star of mass $m_*$ and radius $R_*$ is safe from tidal disruption if and only if its orbit satisfies the condition`

\begin{equation}
r_p \ge r_t
\label{9}
\end{equation}

Here $r_t$  =  $R_*$ $(m_*/M_{BH})^{-1/3}$ is the Roche lobe radius. Therefore, there is a minimum bound on the orbital period below which the star is bound to experience tidal disruption. It is given by,

\begin{equation}
P_{min} = \frac{2\pi}{\sqrt{GM_{BH}}}R_*^{3/2}\left(\frac{M_{BH}}{m_*}\right)^{-1/2}(1-e)^{-3/2}
\label{10}
\end{equation}

This minimum for S301 calculated for $m_*$ = 1.1$M_{\odot}$ and $R_*$ $\sim$ 1.4$R_{\odot}$ is found to be 0.1767
years. Clearly, the star is safe from tidal disruption.

The in-plane LT apsidal precession of the orbit of S301 induced by black hole spin is around $0.11^{\circ}$$\chi$, for black hole spin parallel to the orbital angular momentum of the orbit of the star \citep{El_Dayem2026}. It is found to be of the order of the main Schwarzschild precession of the star S2 whose orbit was previously studied \citep{GRAVITY_Collaboration2020}. While determining the Schwarzschild precession of S2, it was necessary to examine the contamination in the relativistic effect coming from Newtonian perturbation of dark mass (stellar+black holes+dark matter) enclosed within the orbit of S2. \citet{Merritt2010}  investigated the dark mass profile near Sgr A* which can cause orbital precession exceeding the precession induced by the spin and quadrupole moment of the black hole. \citet{Sadeghian2011} showed that orbital precession induced by stars and black holes with 4mpc($\sim$825au) of the GC black hole is smaller than relativistic precession including spin and quadrupole effects. It, however, depends on the assumed density profile of dark matter near the black hole and dark matter microphysics.

The existence of dark matter near the GC black hole is suggested by cosmology and the growth process of massive black holes. N-body simulations suggest \citep{Kuhlen2012} that there must be a cusp of dark matter near the black hole. It causes
a concentration of dark matter particles leading to self-annihilation. Annihilating dark matter can produce an observable signature in the form of gamma radiation \citep{Bringmann2012, Hooper2011}. In their pioneering work, \citet{Gondolo1999} suggested that if a massive black hole grows adiabatically inside a preexisting background dark matter mass profile, the gravity of the hole can cause the formation of a “spike” of dark matter near it. The gravitational effect of a dark matter “spike” can induce orbital precession and swamp the relativistic effect. However, a fully general relativistic treatment of the dark matter distribution near the GC black hole showed that for stars which are capable of testing the “no - hair” theorem, the relativistic effects, including spin and quadrupolar precession, dominate the dark matter effect \citep{Sadeghian2013}. As the nature of dark matter is not known, one can treat it as contamination while trying to test general relativistic effects. It is therefore essential to compute precession induced by the dark matter distribution guided by dark matter microphysics.

Test of new gravitational physics beyond GR with short-period orbits near the GC black hole is another interesting arena of research. Alternatives to GR such as scalar-tensor theory and \textit{f(R)} theory are inspired by string theory \citep{Turyshev2008}. Research in these theories gained momentum after the discovery of accelerated expansion of the
universe \citep{Carroll2004, Nojiri2003}. \citet{Hees2017} constrained the range and strength of a hypothetical Yukawa fifth force with the help of 19 years of observations of the two stars, S2 and S38. Upper bound on the graviton mass has also been derived from the orbit of S2 and is found to be compatible with the bound obtained by gravitational wave measurements of the LIGO observatory \citep{Zakharov2016, Zakharov2019}. Testability of $\textit{f(R)}$ theory of gravity \citep{Sotiriou2010} with the pericentre shift of compact stellar orbits near the GC black hole has been examined by \citet{Kalita2020} and \citet{Paul2023}. Competition between precession induced by the modified gravity theory and precession induced by spin and quadrupole effects has also been investigated \citep{Kalita2021}. The mass of the scalar mode of gravity in these theories has been constrained both from stellar orbits \citep{Kalita2020, Kalita2021} and from the size and shape of the shadow of the GC black hole \citep{Paul2024, Bhattacharjee2026}.

According to string theory, matter is trapped in a 3-dimensional brane of a larger 1+3+D-dimensional spacetime. The extra dimensions may be large as well as compact \citep{ArkaniHamed1998, Randall1999}. \citet{Chamblin2000} reported the horizon structure of black holes forming in the five-dimensional (D=1) Randall-Sundrum theory of gravity. \citet{Dadhich2000} showed that the Reissner-Nordstrom black hole is a natural solution of Einstein’s equations on the brane. However, this solution contains a charge different from electric charge. This is the consequence of the gravitational effect of the fifth dimension. It is known as tidal charge. The tidal charge affects the structure of the 4-dimensional spacetime near a black hole. It has been reported that the astrometric capabilities of GRAVITY and the European Extremely Large Telescope can be used to constrain tidal charge through the measurement of precession of stellar orbits \citep{Zakharov2018-k}. It is therefore essential to examine if some of these effects produce a sizeable fraction of spin and quadrupole-induced precession for stars like S301.

In this work, we study the general relativistic pericentre shift of the orbit of S301 by considering Schwarzschild precession and spin and quadrupole-induced precession and then present the contaminations coming from a possible disk of matter near the
black hole. We also calculate the spin detection significance level. We consider interesting dark matter mass profiles for calculating perturbations in the pure relativistic precession of S301. Finally, we present the challenges in testing the black hole “no - hair” theorem with S301. The novelty of the study is to present quantitative predictions of perturbing effects in testing the “no - hair” theorem through the motion of S301. Unlike existing literature on S301, we consider these perturbations not only from matter
sources but also from new gravitational physics near the black hole.

The paper is organised as follows. Section~\ref{sec:2} summarises general relativistic precession of S301 and discusses possible contamination to LT precession coming from a disk of matter near the black hole. Section~\ref{sec:3} consists of a bound on the black hole spin derived from astrometric observing campaign parameters along with spin detection significance. In Section~\ref {sec:4}, we calculate dark matter-induced precession. Section~\ref{sec:5} discusses challenges in testing the “no - hair” theorem. Section~\ref{sec:6} discusses the results and Section~\ref{sec:7} concludes.

\section{General Relativistic effects on S301 and contamination}
\label{sec:2}
The S-stars orbiting the GC black hole are residing in a nuclear star cluster. They probe strong-field gravity through relativistic precession of their orbits. The general relativistic contributions are Schwarzschild pericentre advance, spin-induced LT precession
(apsidal and nodal), and quadrupole-induced precession. At fixed eccentricity, spin and quadrupole precession strengthen more rapidly ($\sim$$r_p^{-3/2}$ and $r_p^{-2}$ respectively) than Schwarzschild precession ($r_p^{-1}$) as the pericentre distance decreases. On the other hand, stars with highly eccentric orbits that pass close to the black hole are promising probes of the black hole spin and quadrupole moment \citep{Will2008}. For stars such as S301 that pass close to the black hole, higher-order post-Newtonian (PN) corrections can also contribute to the pericentre advance. Following \citet{De_Paolis2011} and \citet{Tucker2019}, we write the general relativistic pericentre advance up to second post-Newtonian (2PN) order in terms of the semi-major axis as follows.

\begin{equation}
\begin{split}
\delta\phi_{prec} = \left(\frac{6\pi GM_{BH}}{c^2a(1-e^2)}+\frac{3\pi G^2M_{BH}^2(18+e^2)}{2c^4a^2(1-e^2)^2}+\frac{8\pi G^{3/2}M^{3/2}_{BH}\chi}{c^3a^{3/2}(1-e^2)^{3/2}}\right)\\
\left(1+\frac{2\chi^2GM_{BH}}{c^2a(1-e^2)}\right)
\end{split}
\label{11}
\end{equation}

It gives the following contributions.

(a)Prograde Schwarzschild pericentre advance up to 2 PN:
\begin{equation}
\delta\phi_{Sch} = \left(\frac{6\pi GM_{BH}}{c^2a(1-e^2)}+\frac{3\pi G^2M_{BH}^2(18+e^2)}{2c^4a^2(1-e^2)^2}\right)
    \label{12}
\end{equation}

(b) Spin-induced precession (contribution linear in spin, $\chi$)
\begin{equation}
\delta\phi_{\chi} = \frac{8\pi G^{3/2}M^{3/2}_{BH}\chi}{c^3a^{3/2}(1-e^2)^{3/2}}
\label{13}
\end{equation}

This is the same as equation (4), the LT apsidal precession in the case where the black hole spin and orbital angular momentum of the stellar orbit are aligned.

(c) Quadrupole-induced precession (terms containing $\chi^2$)
\begin{equation}
\delta\phi_{\chi^2} = \left(\frac{12\pi G^2M^2_{BH}}{a^2c^4(1-e^2)^2}+\frac{3\pi G^3M_{BH}^3(18+e^2)}{a^3c^6(1-e^2)^3}\right)\chi^2
\label{14}
\end{equation}

The rate of astrometric shift of the pericentre is obtained by the relation (see, for example, \citet{Will2008})

\begin{equation}
\dot\theta_k = \frac{\delta\phi_k a sin(i_{obs})}{PD}
\label{15}
\end{equation}

\begin{figure}
    \centering
    \includegraphics[width=0.49\textwidth]{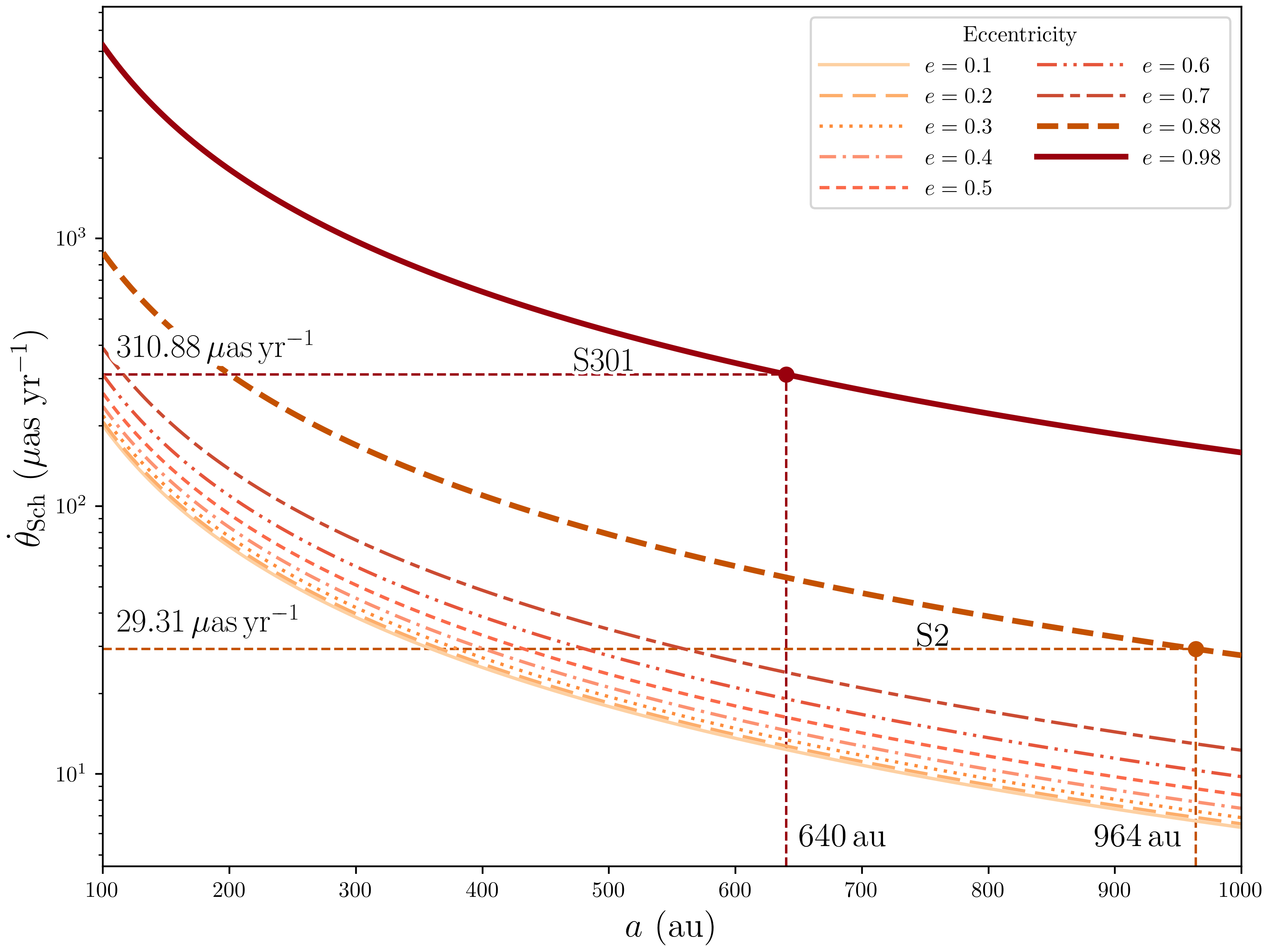}
    \caption{Schwarzschild astrometric shift of the pericentre for compact stellar orbits near
the GC black hole with respect to semi-major axis, plotted for various eccentricities. The
stars S2 and S301 are marked with their semi-major axis and eccentricity.}
    \label{fig:4}
\end{figure}

\begin{figure*}
    \centering
    \begin{minipage}[t]{0.49\textwidth}
        \centering
        \includegraphics[width=\linewidth]{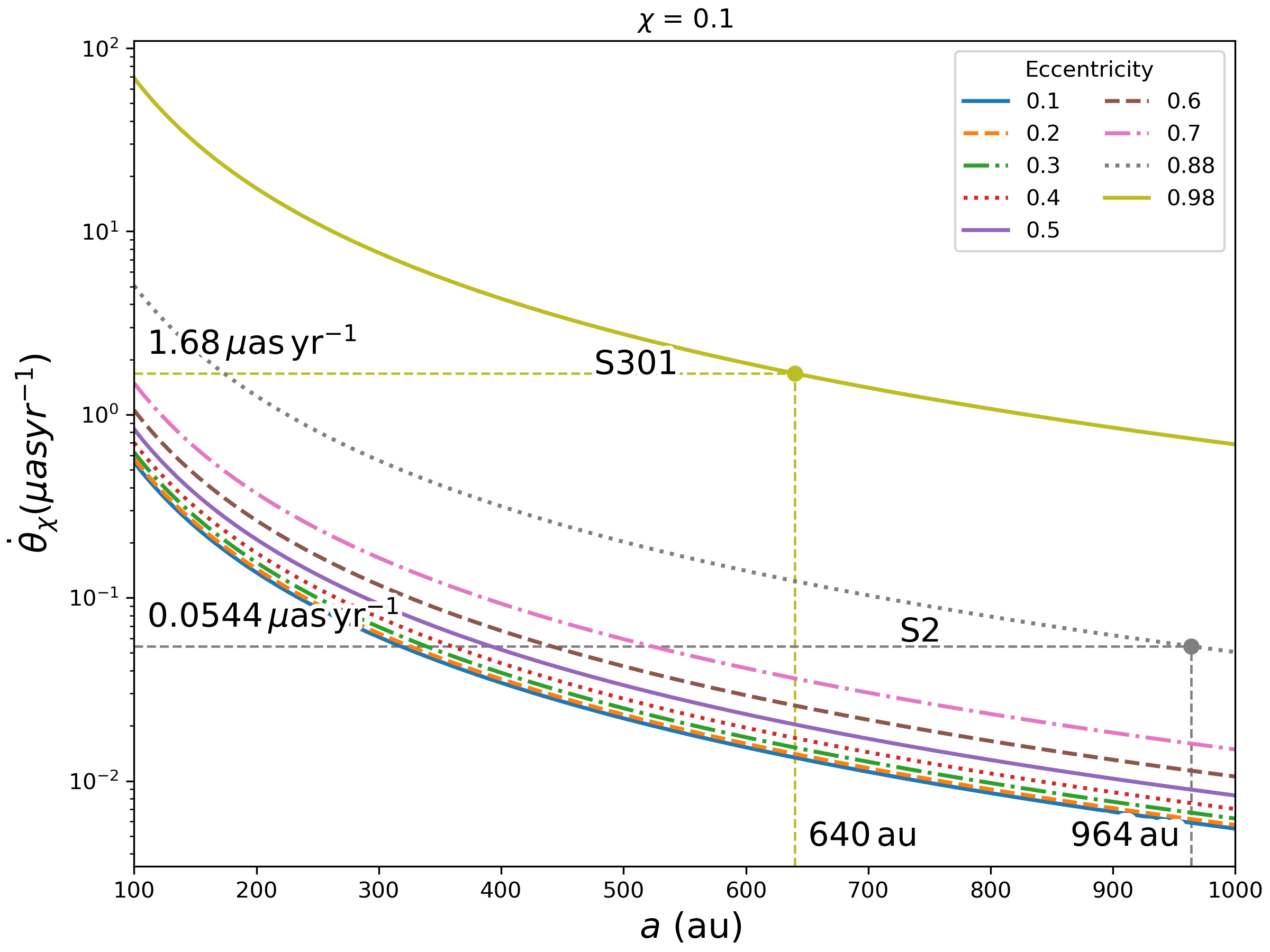}
        \textbf{(a)}\par\smallskip
            \end{minipage}\hfill
    \begin{minipage}[t]{0.49\textwidth}
        \centering
        \includegraphics[width=\linewidth]{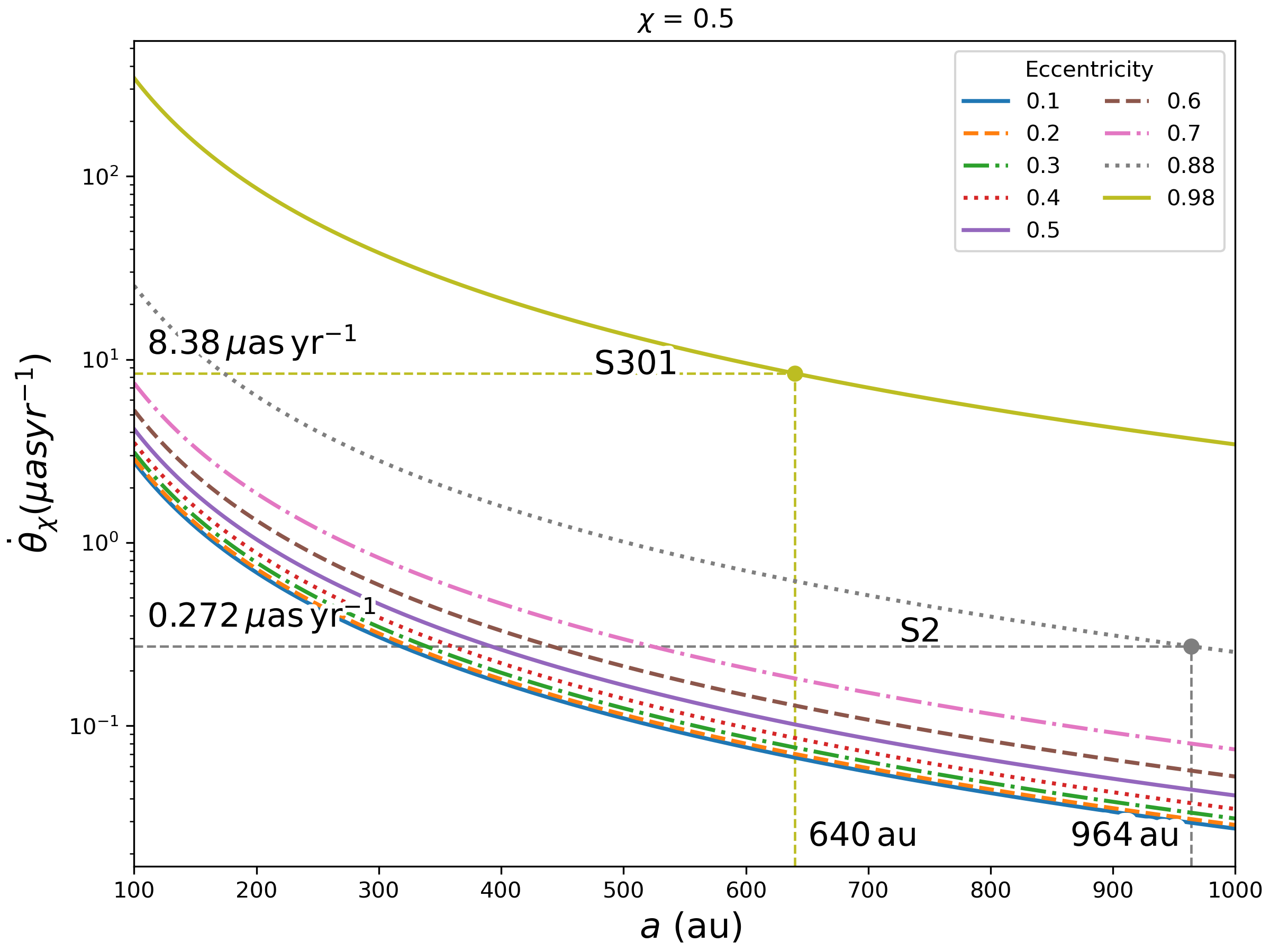}
        \textbf{(b)}\par\smallskip
          \end{minipage}\hfill
    \begin{minipage}[t]{0.49\textwidth}
        \centering
        \includegraphics[width=\linewidth]{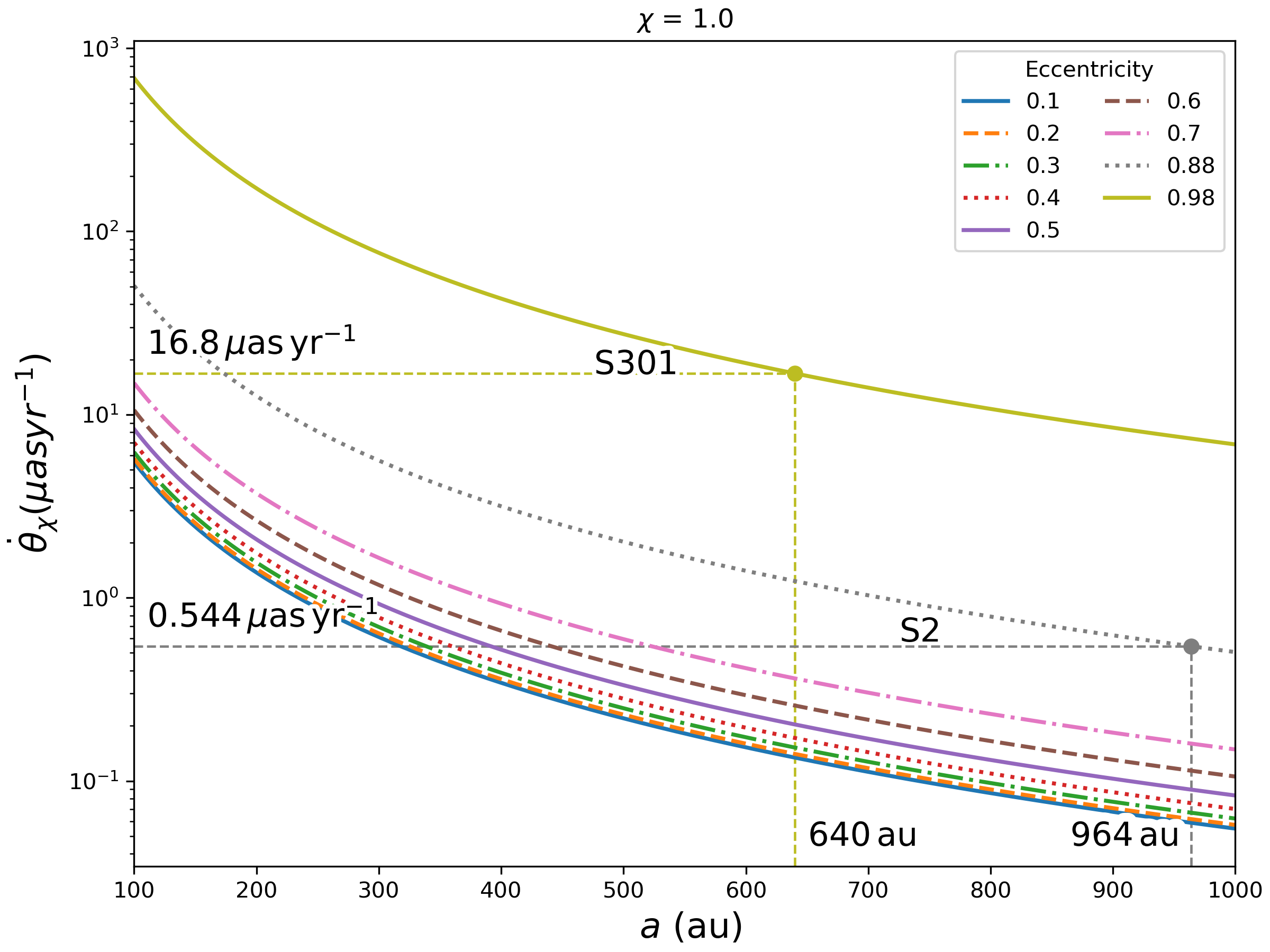}
        \textbf{(c)}\par\smallskip
            \end{minipage}
   \caption{ Astrometric shift of the pericentre for compact stellar orbits due to LT apsidal
effect near the GC black hole with respect to semi-major axis, plotted for various
eccentricities. The spin parameter of the black hole is taken as $\chi$ = 0.1 (panel (a)), 0.5
(panel (b)) and 1.0 (panel (c)). The stars S2 and S301 are marked with their semi-major
axis and eccentricity.}
    \label{fig:5}
\end{figure*}

\begin{figure*}
    \centering
    \begin{minipage}[t]{0.49\textwidth}
        \centering
        \includegraphics[width=\linewidth]{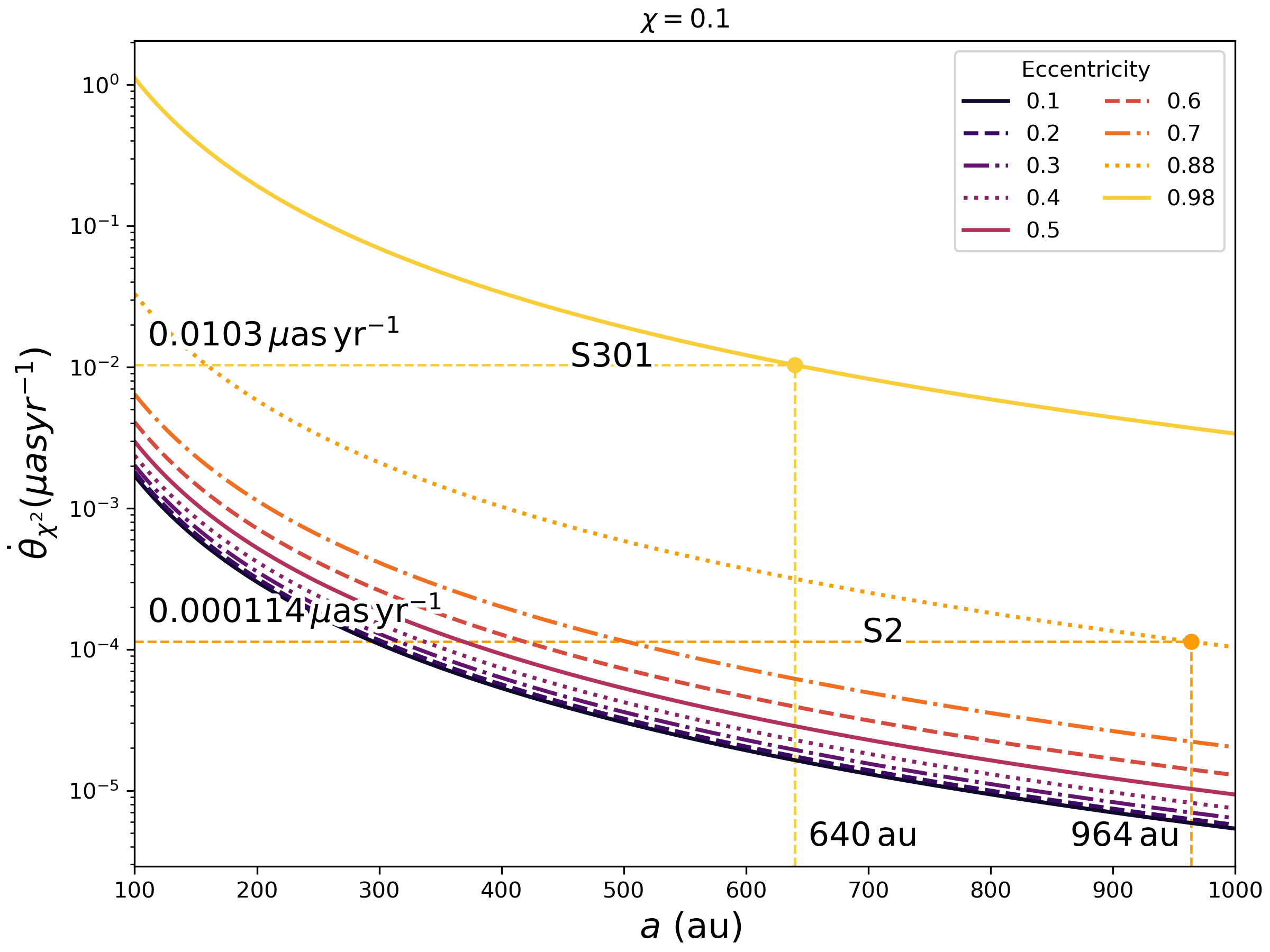}
        \textbf{(a)}\par\smallskip
            \end{minipage}\hfill
    \begin{minipage}[t]{0.49\textwidth}
        \centering
        \includegraphics[width=\linewidth]{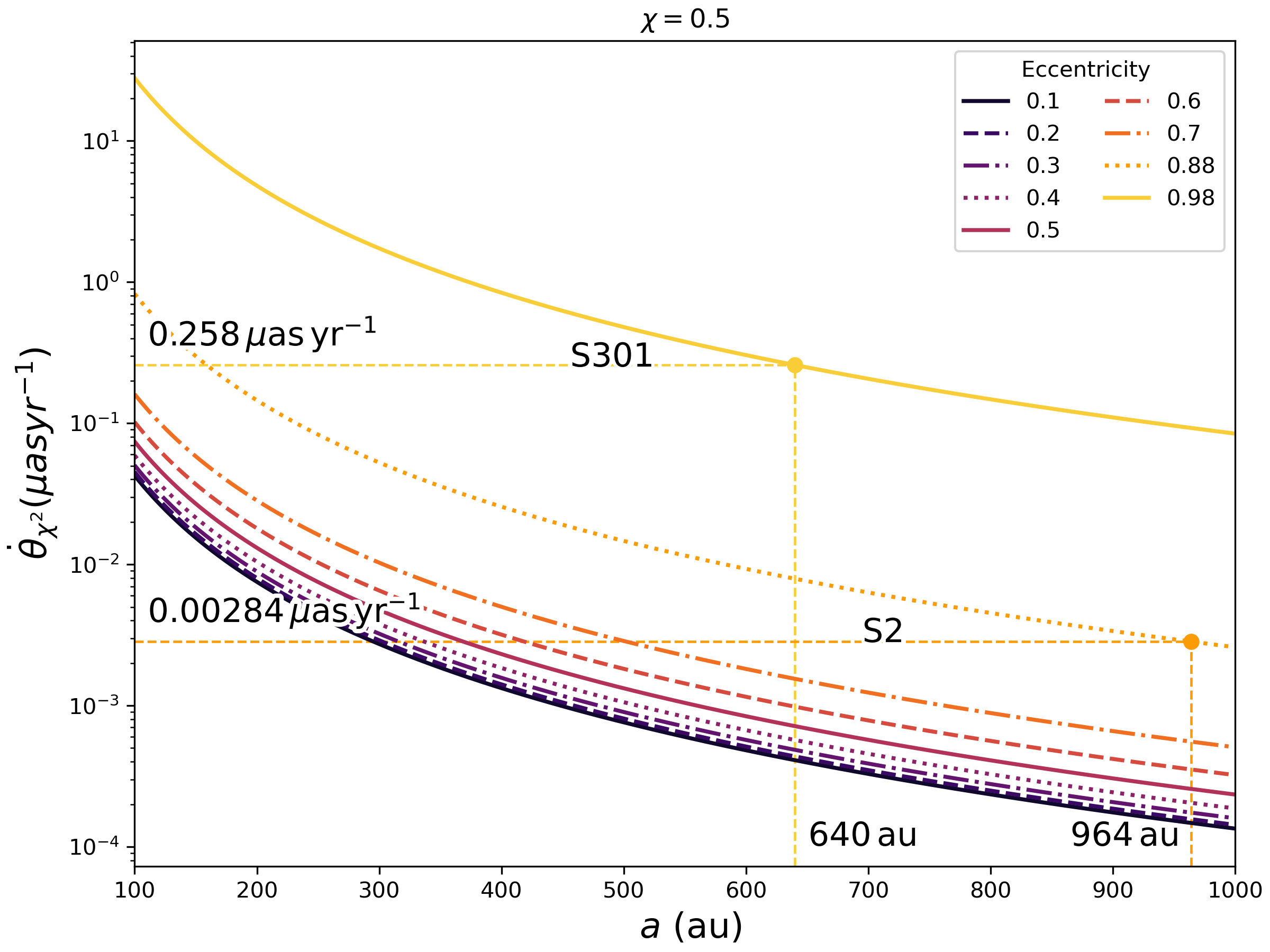}
        \textbf{(b)}\par\smallskip
          \end{minipage}\hfill
    \begin{minipage}[t]{0.49\textwidth}
        \centering
        \includegraphics[width=\linewidth]{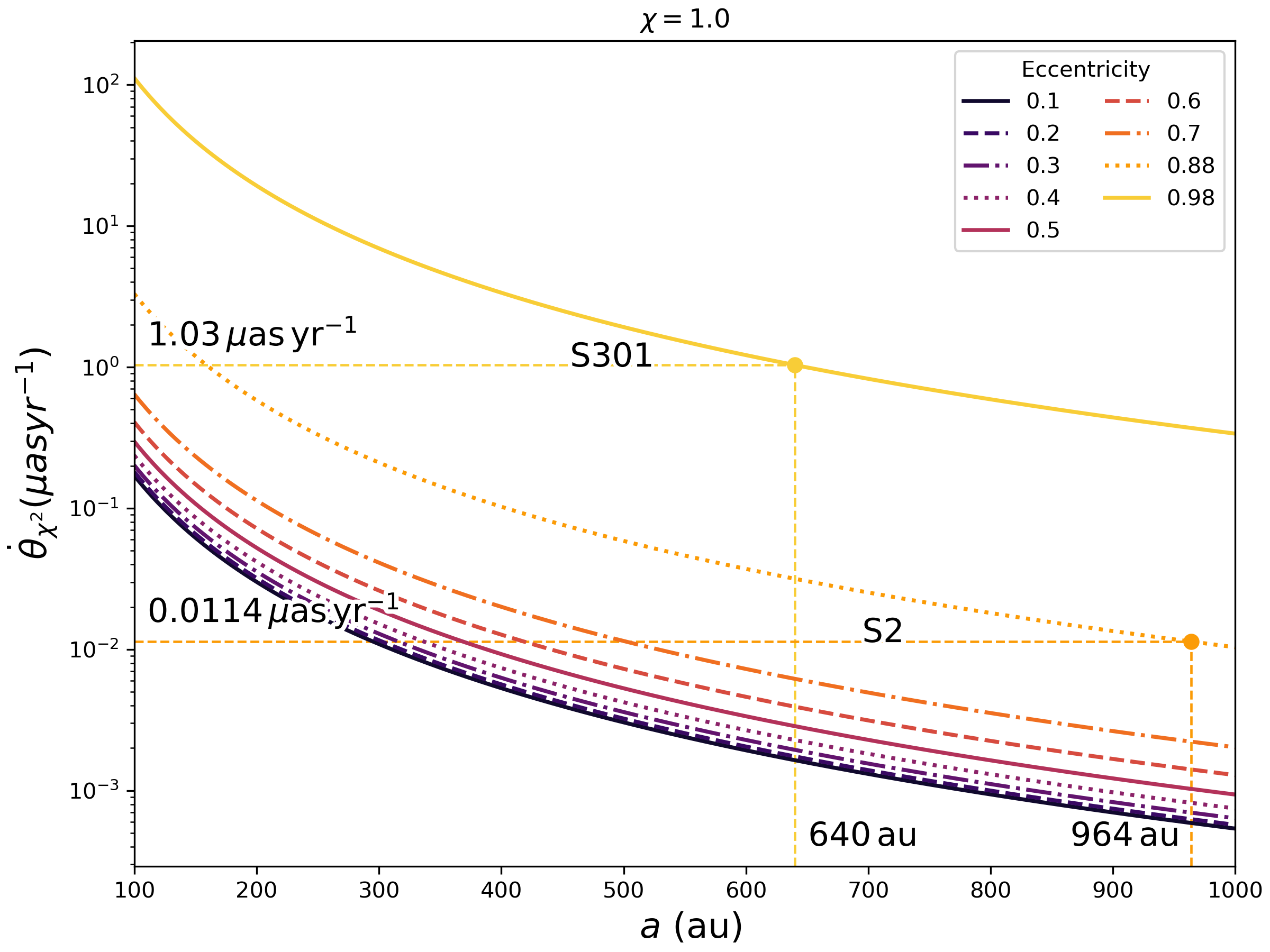}
        \textbf{(c)}\par\smallskip
            \end{minipage}
   \caption{ Astrometric shift of the pericentre for compact stellar orbits due to quadrupole
moment effect near the GC black hole with respect to semi-major axis, plotted for various
eccentricities. The spin parameter of the black hole is taken as $\chi$ = 0.1 (panel (a)), 0.5
(panel (b)) and 1.0 (panel (c)). The stars S2 and S301 are marked with their semi-major
axis and eccentricity.}
    \label{fig:6}
\end{figure*}

\begin{figure*}
    \centering
    \begin{minipage}[t]{0.49\textwidth}
        \centering
        \includegraphics[width=\linewidth]{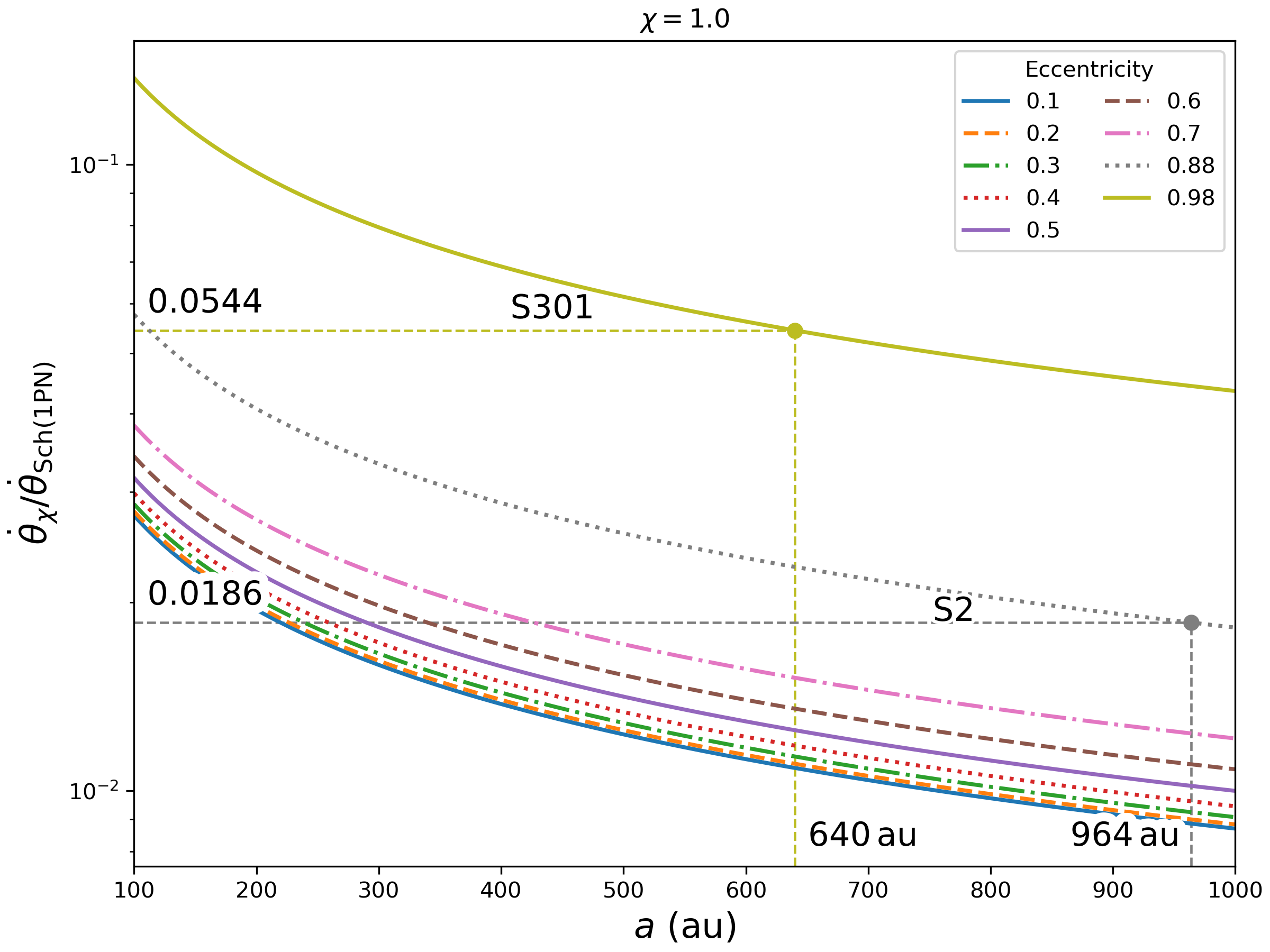}
        \textbf{(a)}\par\smallskip
            \end{minipage}
             \begin{minipage}[t]{0.49\textwidth}
        \centering
        \includegraphics[width=\linewidth]{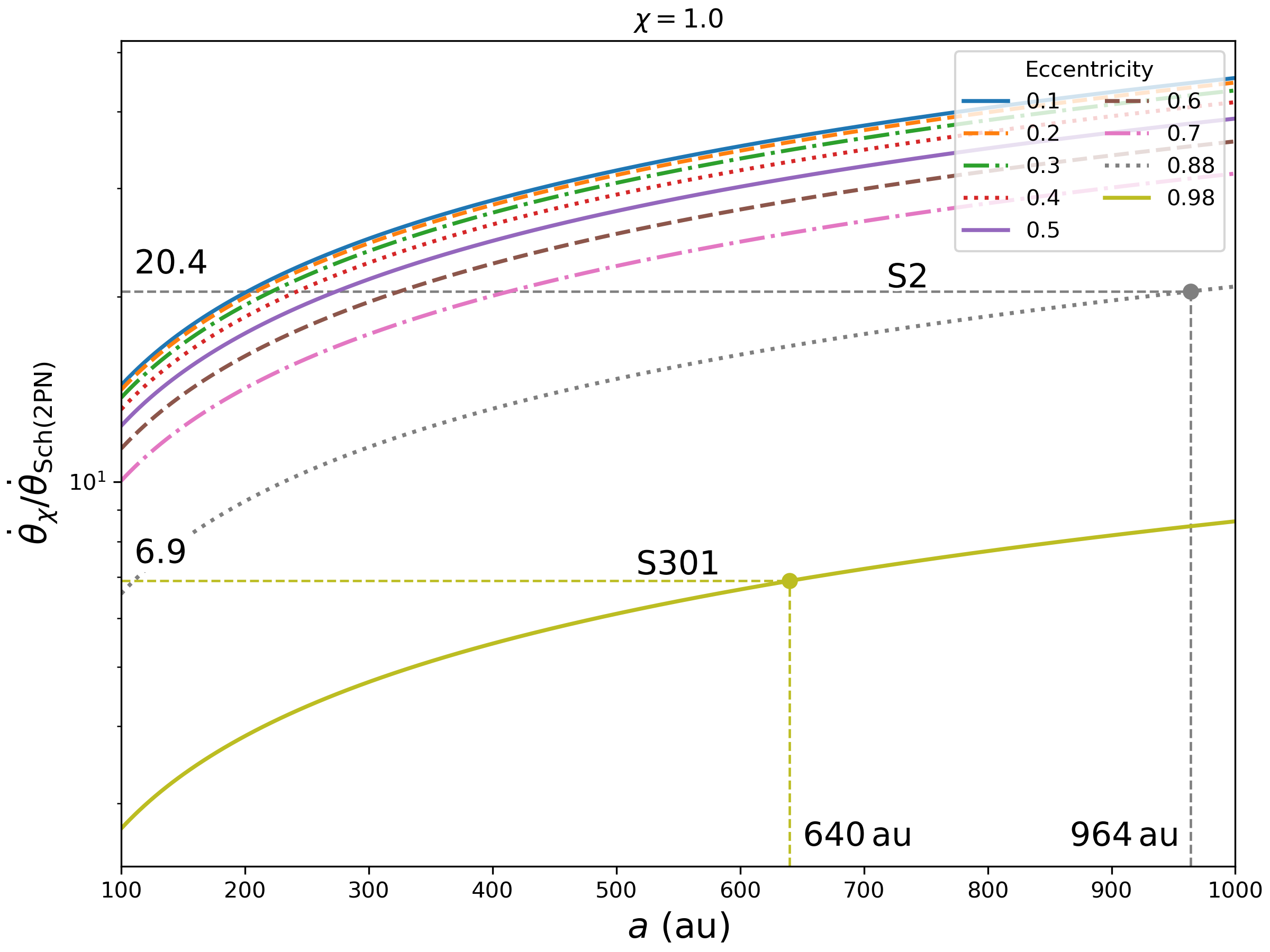}
        \textbf{(b)}\par\smallskip
          \end{minipage}
   \caption{Ratio of LT apsidal precession rate to Schwarzschild 1PN (panel (a)) and
Schwarzschild 2PN (panel (b)) effects plotted for a maximally spinning black hole.}
    \label{fig:7}
     \end{figure*}

\begin{figure*}
    \centering
    \begin{minipage}[t]{0.49\textwidth}
        \centering
        \includegraphics[width=\linewidth]{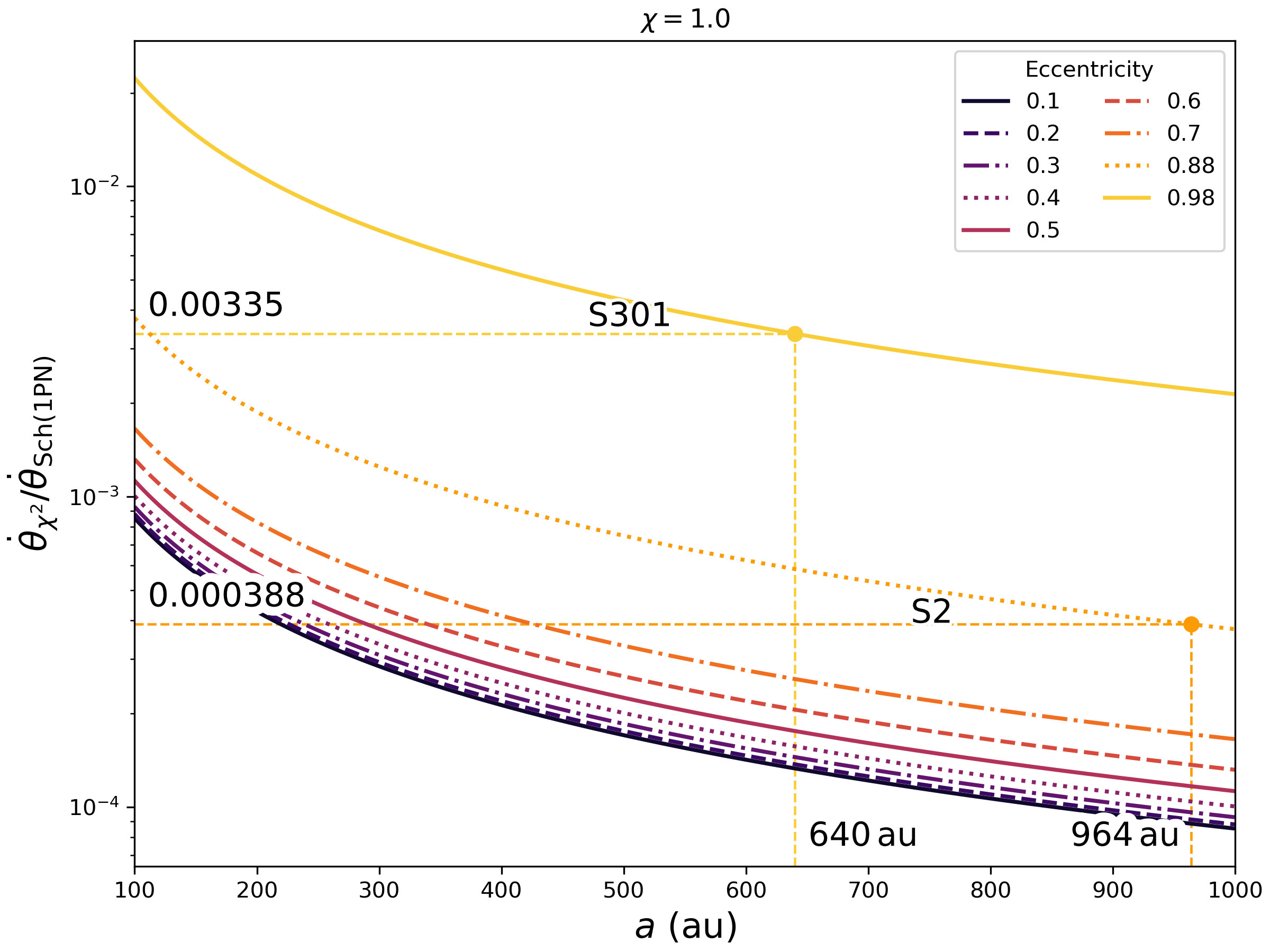}
        \textbf{(a)}\par\smallskip
            \end{minipage}
             \begin{minipage}[t]{0.49\textwidth}
        \centering
        \includegraphics[width=\linewidth]{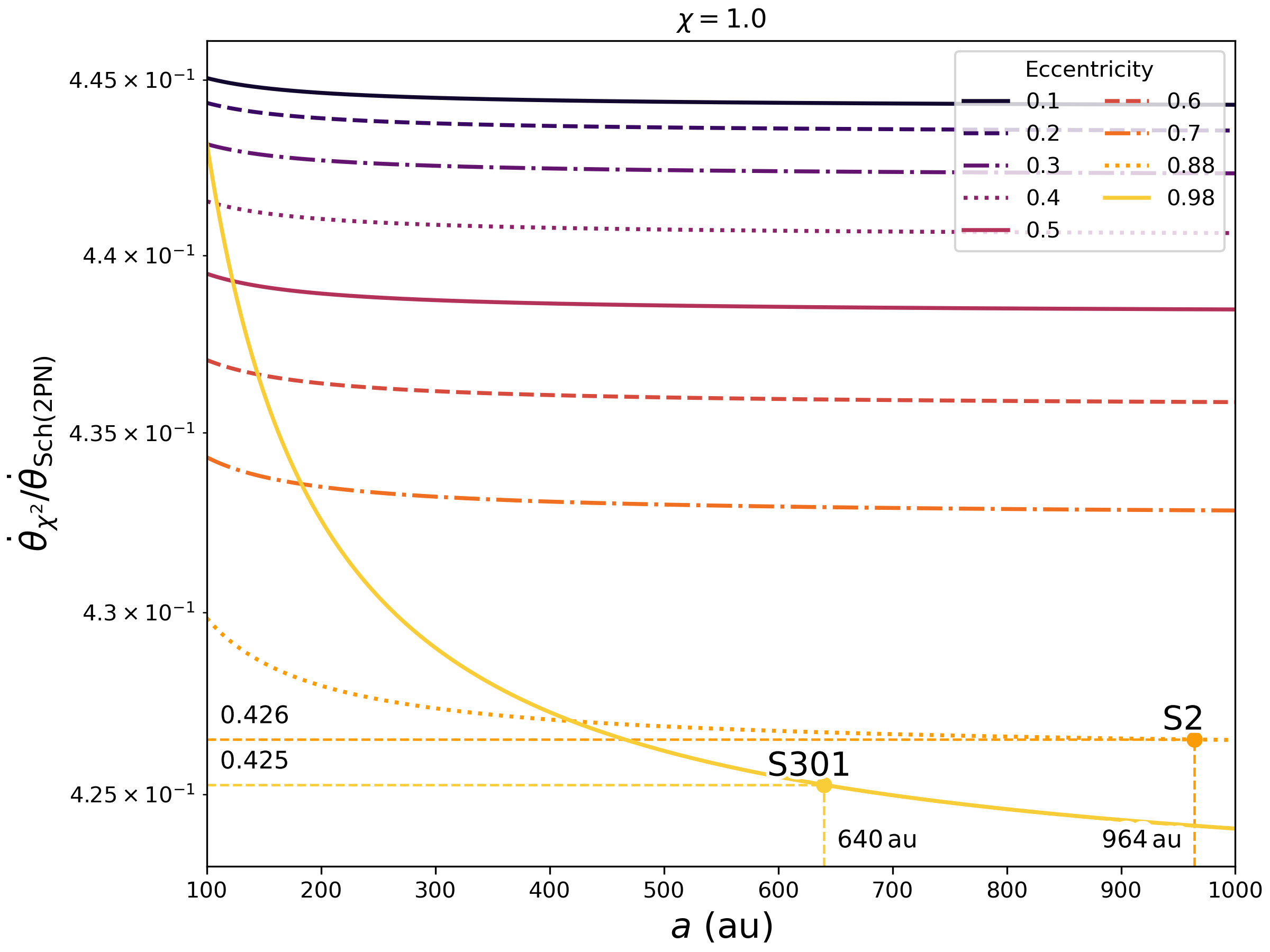}
        \textbf{(b)}\par\smallskip
          \end{minipage}
    \caption{Ratio of quadrupole induced precession rate to Schwarzschild 1PN (panel (a))
and Schwarzschild 2PN (panel (b)) effects plotted for a maximally spinning black hole.}
    \label{fig:8}
\end{figure*}

Here $\textit{k}$ is the contribution index (three contributions mentioned above- Sch, $\chi$ and $\chi^2$) and $i_{obs}$ is the inclination angle of the stellar orbit with respect to the observer's line of sight, which we assume as $i_{\\obs}$ = 90$^{\circ}$. Figures \ref{fig:4}, \ref{fig:5} and \ref{fig:6} display the variation of these astrometric precession rates with respect to the semi-major axis. The semi-major axis is considered from 100 au up to 1000 au. For spin and quadrupole-induced precession rates (Figure \ref{fig:5} and Figure \ref{fig:6}) the black hole spin is taken as $\chi$ = 0.1, 0.5 and 1.0. Orbital eccentricities in all cases are taken in the range e = 0.1 - 0.98. For a maximally spinning black hole ($\chi$ =1.0) we also estimate the ratio of spin and quadrupole-induced precession rates to 1PN and 2PN contributions to the Schwarzschild precession rate. These are displayed in Figure \ref{fig:7} and Figure \ref{fig:8}.

\begin{figure}
    \centering
    \includegraphics[width=0.49\textwidth]{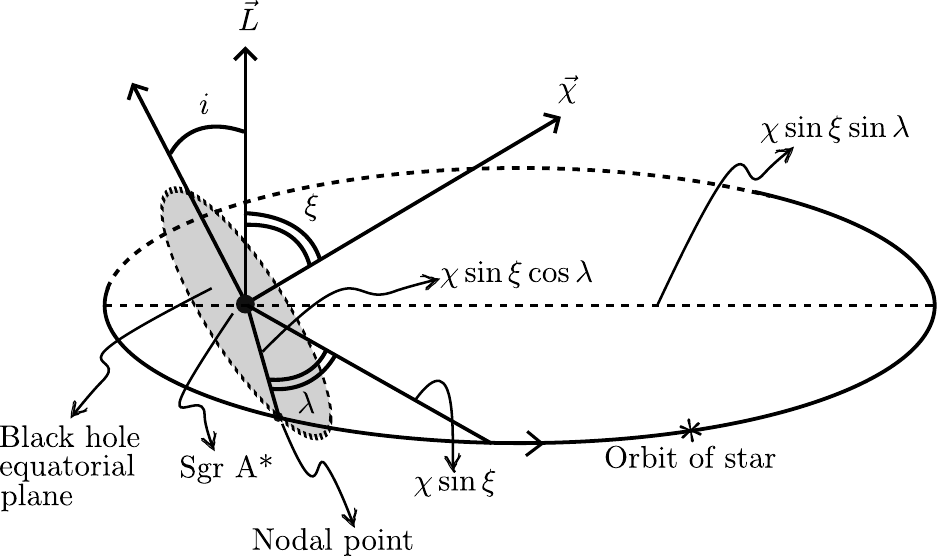}
    \caption{Orientation geometry of black hole spin, stellar orbit and observer plane.}
    \label{fig:9}
\end{figure}

If the black hole spin and orbital angular momentum of the stellar orbit are not aligned, there will be non-zero nodal precession in addition to the apsidal in-plane precession displayed in equation (\ref{4}) or (\ref{13}). If $\xi$ is the angle between the spin of the GC black hole ($\vec{\chi}$) and the orbital angular momentum vector ($\vec{L}$) of the stellar orbit and $\lambda$ is the azimuth angle of
the projection of the spin on the orbital plane with respect to the ascending node, then the components of the black hole spin in the orbital frame of reference are ($\chi$$sin\xi$$cos\lambda$, $\chi$$sin\xi$$sin\lambda$, $\chi$$cos\xi$)(see Figure\ref{fig:9}). The third component determines the apsidal precession, the second component determines the nodal precession, and the first component determines the drift of inclination between the observer plane and the orbital plane of the star \citep{Piran2026}. If $\textit{i}$ is the inclination of the orbit with respect to the observer plane, then LT apsidal and nodal precession are expressed in terms of pericentre
distance $(r_p)$ as \citep{El_Dayem2026,Piran2026},

\begin{equation}
\delta\phi_{\chi}^{LT-apsidal} = 8\pi\chi cos{\xi}\left(\frac{GM_{BH}}{c^2r_p(1+e)}\right)^{3/2}
\label{16}
\end{equation}

\begin{equation}
\delta\phi_{\chi}^{LT-nodal} = 4\pi\chi \left(\frac{sin{\xi}sin{\lambda}}{sini}\right)\left(\frac{GM_{BH}}{c^2r_p(1+e)}\right)^{3/2}
\label{17}
\end{equation}

Both of them are 1.5 PN effects. An extended mass distribution within the apocentre of the orbit produces a Newtonian perturbation in the nodal precession. \citet{Piran2026} published a detailed account of Newtonian nodal precession by considering a thin disk of matter near the black hole. A thin disk produces a maximum quadrupole moment and hence large Newtonian precession. The disk mass was considered to be around 1000$M_{\odot}$, keeping in view the upper bound of 1200$M_{\odot}$ within the apocentre of the S2 star \citep{GRAVITY_Collaboration2024}. The disk contribution to nodal precession of S301 was calculated for three cases- (a) disk radius being greater than apocentre size, (b) disk radius being greater than or equal to pericentre distance but smaller than or equal to apocentre distance and (c) disk radius being smaller than pericentre distance. They are named embedded orbit, crossing orbit and interior quadrupole, respectively. Disk mass surface density was considered as $\sigma(r)$ $\propto$ $r^{\alpha}$. $\alpha$ = -1 corresponds to a Mestel disk, which is used for modelling rotation in barred and spiral galaxies \citep{Mestel1963}. For a uniform disk mass ($\alpha$ = 0), the disk contribution for embedded and crossing orbits becomes

\begin{equation}
\delta\phi_{disk}^{nodal} (I) \sim \frac{M_{disk}}{M_{BH}}cosi \frac{1}{[(1+e)^{3/2}(1-e)^{1/2}]}
\label{18}
\end{equation}

For the interior quadrupole the disk contribution becomes

\begin{equation}
\delta\phi_{disk}^{nodal} (II) \sim \frac{3\pi}{4}\frac{M_{disk}}{M_{BH}}cosi \left(\frac{R_{disk}}{r_p(1+e)}\right)^2
\label{19}
\end{equation}

For Mestel disk profile, $\delta\phi_{disk}^{(nodal)}(I)$ becomes free from the eccentricity factor and $\delta\phi_{disk}^{(nodal)}(II)$ contains the numerical factor 3$\pi$/6 instead of 3$\pi$/4 \citep{Piran2026}. Here $M_{disk}$$\approx$1000$M_{\odot}$  and $R_{disk}$ is the disk radius. If the observer reference plane is the same as the black hole equatorial plane, then $sin\xi$$sin\lambda $= $sini$ \citep{Piran2026}. Under this condition, the Newtonian disk-to-relativistic precession ratios become

\begin{equation}
\frac{\delta\phi_{disk}^{(nodal)(I)}}{\delta\phi_{\chi}^{(LT-nodal)}} \approx \frac{M_{disk}}{M_{BH}}\frac{(1-e)^{-1/2}cosi}{4\pi \chi}\left(\frac{r_pc^2}{GM_{BH}}\right)^{3/2}
\label{20}
\end{equation}

\begin{equation}
\frac{\delta\phi_{disk}^{(nodal)(II)}}{\delta\phi_{\chi}^{(LT-nodal)}} \approx \frac{3}{16\chi} \frac{M_{disk}}{M_{BH}}\frac{(1+e)cosi}{r_p^{1/2}(\frac{GM_{BH}}{c^2})^{3/2}} R^2_{disk}
\label{21}
\end{equation}

It is evident that lower black hole spin and wider pericentre distance weaken the spin signal in the case of embedded and crossing orbits. A highly spinning black hole minimises the disk contribution for smaller pericentre distance orbits. For the interior quadrupole, high black hole spin and a small disk radius ($R_{disk}$$\ll$$r_p$) weaken the disk signal. A lower black hole spin and a larger disk size ($R_{disk}$$\gg$$r_p$) reduce the spin signal.

However, one cannot rule out the possibility of degeneracy. \citet{Will2008} and \citet{Heisel2022} showed that multiple stars can be used to break degeneracy and extract the relativistic nodal precession. Newtonian precession (disk contribution) dominates when the star approaches the apocentre half of the orbit. Stars with apocentre distances of the same order have comparable Newtonian contributions \citep{Piran2026}. LT nodal precession, however, steeply rises as $r_p^{-3/2}$. \citet{Piran2026} presented a joint analysis of S2 and S301 in an attempt to extract the relativistic signal $\delta\phi_{\chi}^{(LT-nodal)}$. The method is as follows. Disk contributions of S301 and S2 are of the same order. S38 and S55 are the other two stars which roughly share the same apocentres as those of S2 and S301 and hence share the same order of disk contributions. Table~\ref{Table1} shows the ratios of disk contributions for embedded or crossing orbits (equation (\ref{22})) and interior quadrupole (equation (\ref{23})) in a uniform disk ($\alpha$ = 0). The ratios for Mestel disk profile ($\alpha$ = -1) are shown in Table~\ref{Table2} (equations (\ref{24}) and (\ref{25})). The individual disk contributions for the two disk models are displayed in \citet{Piran2026}.

\begin{equation}
\left[\frac{(Disk)_{S301}}{(Disk)_*}\right]^{\alpha = 0}_{embedded/crossing} = \frac{(1+e_*)^{3/2}(1-e_*)^{1/2}}{(1+e_{S301})^{3/2}(1-e_{S301})^{1/2}}
\label{22}
\end{equation}

\begin{equation}
\left[\frac{(Disk)_{S301}}{(Disk)_*}\right]^{\alpha = 0}_{interior} = \left( \frac{r_{p*}(1+e_*)}{r_{pS301}(1+e_{S301})}\right)^2
\label{23}
\end{equation}

\begin{equation}
\left[\frac{(Disk)_{S301}}{(Disk)_*}\right]^{\alpha = -1}_{embedded/crossing} \approx 1
\label{24}
\end{equation}

\begin{equation}
\left[\frac{(Disk)_{S301}}{(Disk)_*}\right]^{\alpha = -1}_{interior} = \left( \frac{r_{p*}(1+e_*)}{r_{pS301}(1+e_{S301})}\right)^2
\label{25}
\end{equation}

Here the suffix * represents three stars S2, S38 and S55. Their eccentricities and pericentre distances are ($e_{*}$, $r_{p*}$) = (0.88, 116au), (0.81, 211au ) and (0.73, 220au).

 \begin{table}
	\centering
	\caption{Ratios of disk contributions for embedded or crossing orbits and interior quadrupole in the presence of a uniform disk.}
	\label{Table1}
	\begin{tabular}{lccr} % four columns, alignment for each
		\hline
		Orbits  & $\frac{(Disk)_{S301}}{(Disk)_{S2}}$ & $\frac{(Disk)_{S301}}{(Disk)_{S38}}$ & $\frac{(Disk)_{S301}}{(Disk)_{S55}}$\\
		\hline
		Embedded/crossing & 2.27 & 2.69 & 3.0\\
		Interior quadrupole & 73.63 & 226.86 & 224.52\\
		\hline
	\end{tabular}
\end{table}

\begin{table}
	\centering
	\caption{Ratios of disk contributions for embedded or crossing orbit
and interior quadrupole in presence of a Mestel disk.}
	\label{Table2}
	\begin{tabular}{lccr} % four columns, alignment for each
		\hline
		Orbits  & $\frac{(Disk)_{S301}}{(Disk)_{S2}}$ & $\frac{(Disk)_{S301}}{(Disk)_{S38}}$ & $\frac{(Disk)_{S301}}{(Disk)_{S55}}$\\
		\hline
		Embedded/crossing & 1 & 1 & 1\\
		Interior quadrupole & 2.27 & 2.69 & 3.0\\
		\hline
	\end{tabular}
\end{table}

If $\delta\phi^{total}_{(nodalS301)}$ and $\delta\phi^{total}_{(nodal*)}$are total measured nodal precessions of S301 and any one
of the other three stars, then the relativistic nodal precession signal $\delta\phi^{(LT-nodalS301)}_{\chi}$ for the star S301 can be extracted from the following relation.

\begin{equation}
\begin{split}
\delta\phi^{total}_{(nodalS301)} - \delta\phi^{total}_{(nodal*)}
 = \delta\phi^{(LT-nodalS301)}_{\chi}\\
 \left[1- \frac{\delta\phi^{(LT-nodal_*)}_{\chi}}{\delta\phi^{(LT-nodalS301)}_{\chi}}\right]\\
 + \delta\phi^{(disk - nodal_*)}\left[\frac{\delta\phi^{(disk - nodalS301)}}{\delta\phi^{(disk - nodal_*)}} - 1\right]
\label{26}
\end{split}
\end{equation}

The second term in the first bracket of the right-hand side is calculated from the prediction of relativistic
nodal precession of the two stars. The second bracket can be computed from the values of disk
contributions in Table~\ref{Table1}  and Table~\ref{Table2}. It is seen that in the case of an interior quadrupole produced by a uniform disk, the disk contributions significantly vary among stars (see Table~\ref{Table1}). In that case the disk contribution from any star (*) produces an additional signal ~  $(R_{disk}/r_{p*}(1+e*))^{2}$. This is uncertain by a factor of the disk radius. This makes it challenging to extract the relativistic nodal precession signal. This challenge is absent in the case of the Mestel disk, where disk contributions are of the same order among stars for both embedded/crossing orbits and interior quadrupole (see Table~\ref{Table2}).

\section{Spin of the GC black hole with S301}
\label{sec:3}
As discussed by \citet{Waisberg2018}, the detection of the higher-order effect of black hole spin requires compact stellar orbits. Discovery of S301 meets the requirement. Other stars being situated at a large distance from the black hole are insensitive to spin-induced precession. It is expected that there is a fair chance to measure the spin of the black hole through the compact orbit of S301 within a decade \citep{El_Dayem2026}. \citet{Waisberg2018}  found the joint bounds on semi-major axis ($\textit{a}$) and orbital eccentricity ($\textit{e}$) of stellar orbits which are to be satisfied for detection of a given value of black hole spin with a given number of observing campaigns, amount of observing time and astrometric accuracy. This forecast used the astrometric capability of GRAVITY in the range 10 -100$\mu$as. In this section we study the spin detection significance for a particular spin of the black hole, astrometric accuracy and chosen time and number of measurements of the observing campaign for orbital parameters of S301. Then we find the lower bound on black hole spin to be measured with S301.

The significance of a spin detection $\sigma$ through astrometric observation campaign of total duration of $\textit{T}$ years, number of observations $N_{obs}$ with a detector of astrometric accuracy $\sigma_a$ is given by \citep{Waisberg2018}

\begin{equation}
\sigma \approx \frac{\delta x^T_{astro}}{\sqrt{N_{obs}}\sigma_a}
\label{27}
\end{equation}

Here $\delta x^T_{astro}$ is the total cumulative astrometric shift of the pericentre due to the spin effect over a duration of \textit{T} years. This is expressed as

\begin{equation}
\delta x^T_{astro} = \frac{\delta\phi_{\chi}}{P}T(\frac{a}{D})
\label{28}
\end{equation}

 Here $\delta\phi_{\chi}$ is the spin-induced precession expressed in Section~\ref{sec:2}. D is the distance to the black hole. Therefore, with Kepler’s law for period, P, the spin detection significance is obtained as

\begin{equation}
\sigma = \frac{2\chi T(GM_{BH})^2}{Da^2c^3(1-e^2)^{3/2}}\frac{1}{\sqrt{N_{obs}}\sigma_a}
\label{29}
\end{equation}

The $\sigma$ contours for two astrometric accuracies $\sigma_a$ = 10$\mu$as, 100$\mu$as are shown in Figure \ref{10} for spin range $\chi$ = 0.1 - 1.0.

\begin{figure*}
    \centering

    \includegraphics[width=0.32\textwidth]{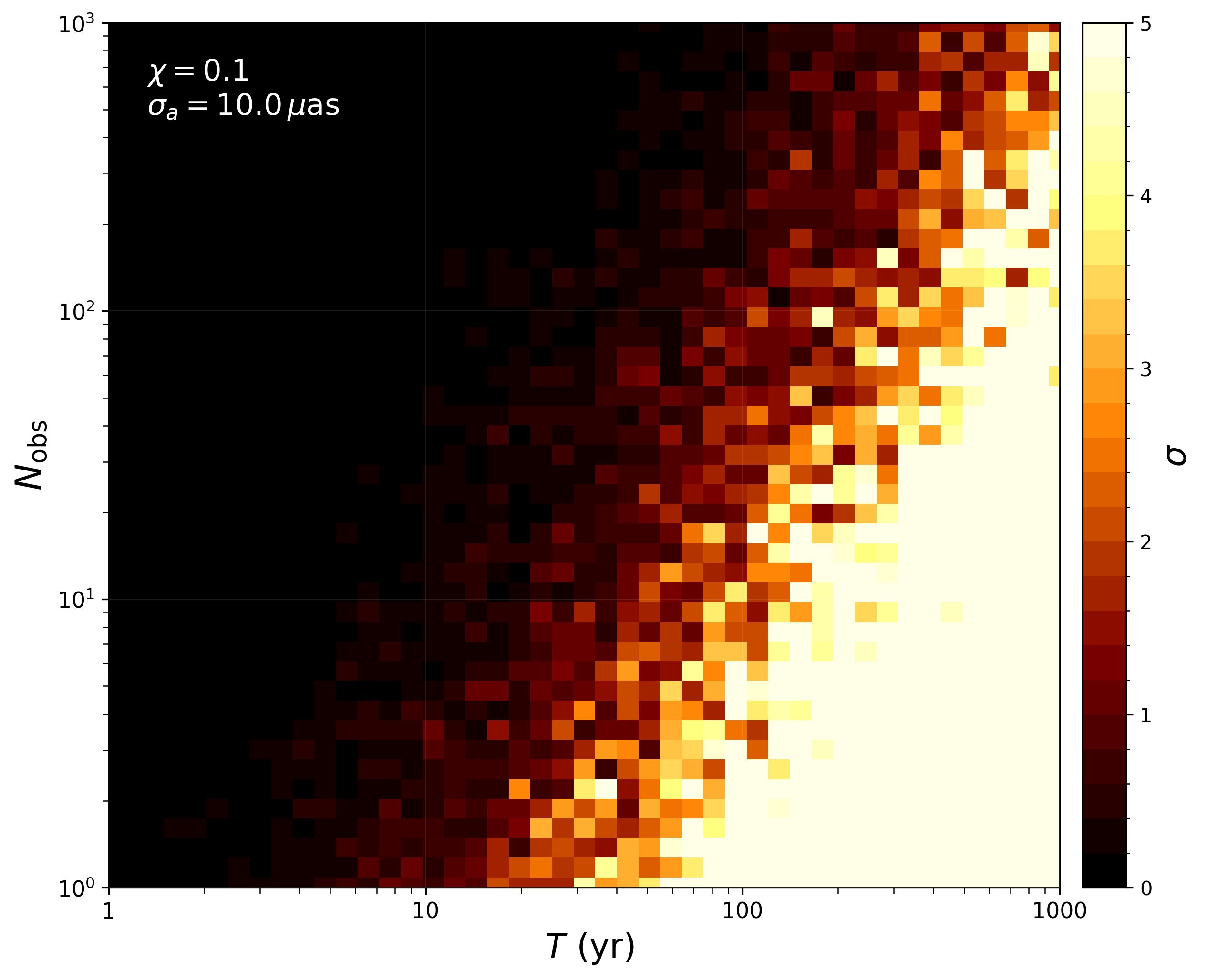}\hfill
    \includegraphics[width=0.32\textwidth]{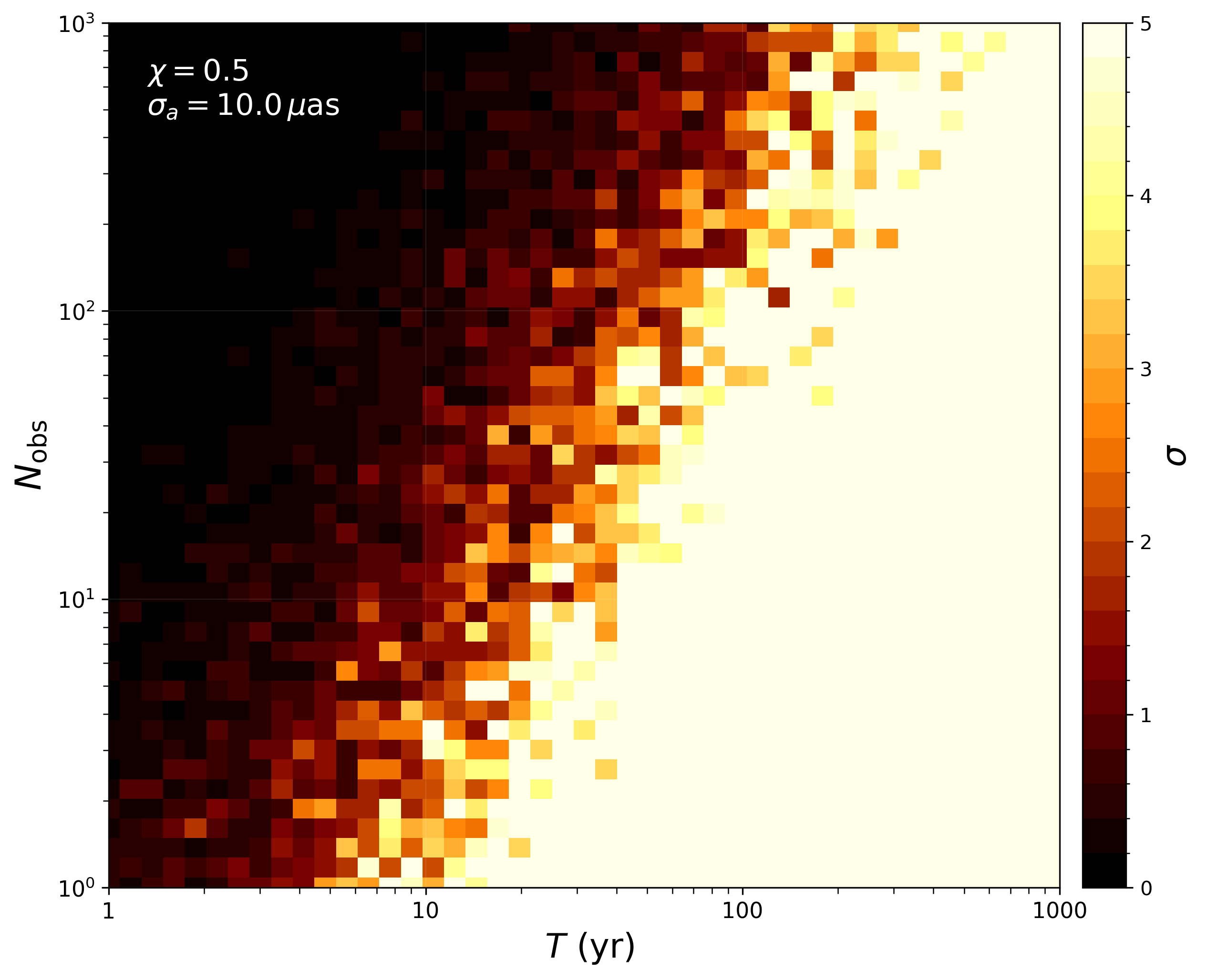}\hfill
    \includegraphics[width=0.32\textwidth]{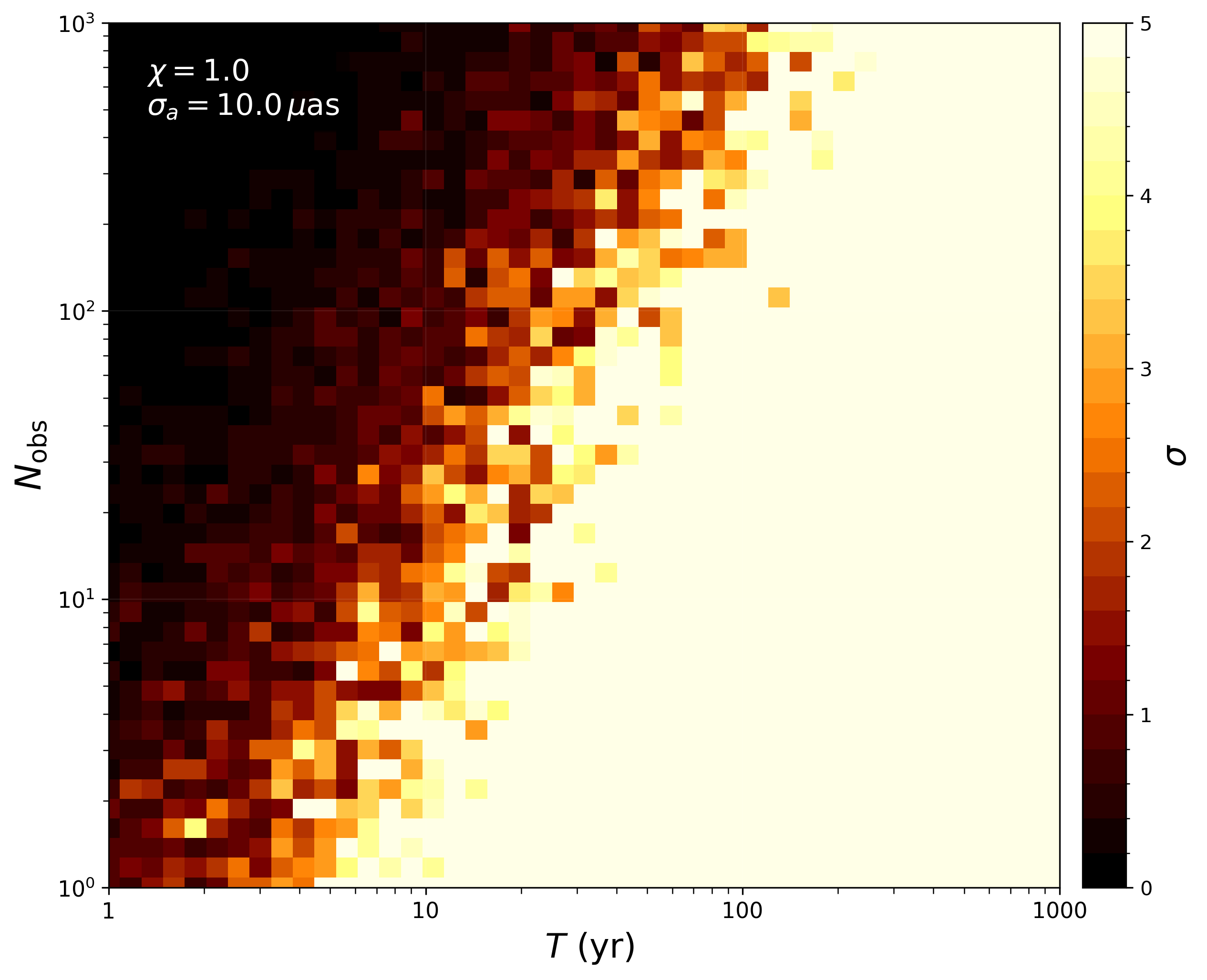}

    \par\medskip

    \includegraphics[width=0.32\textwidth]{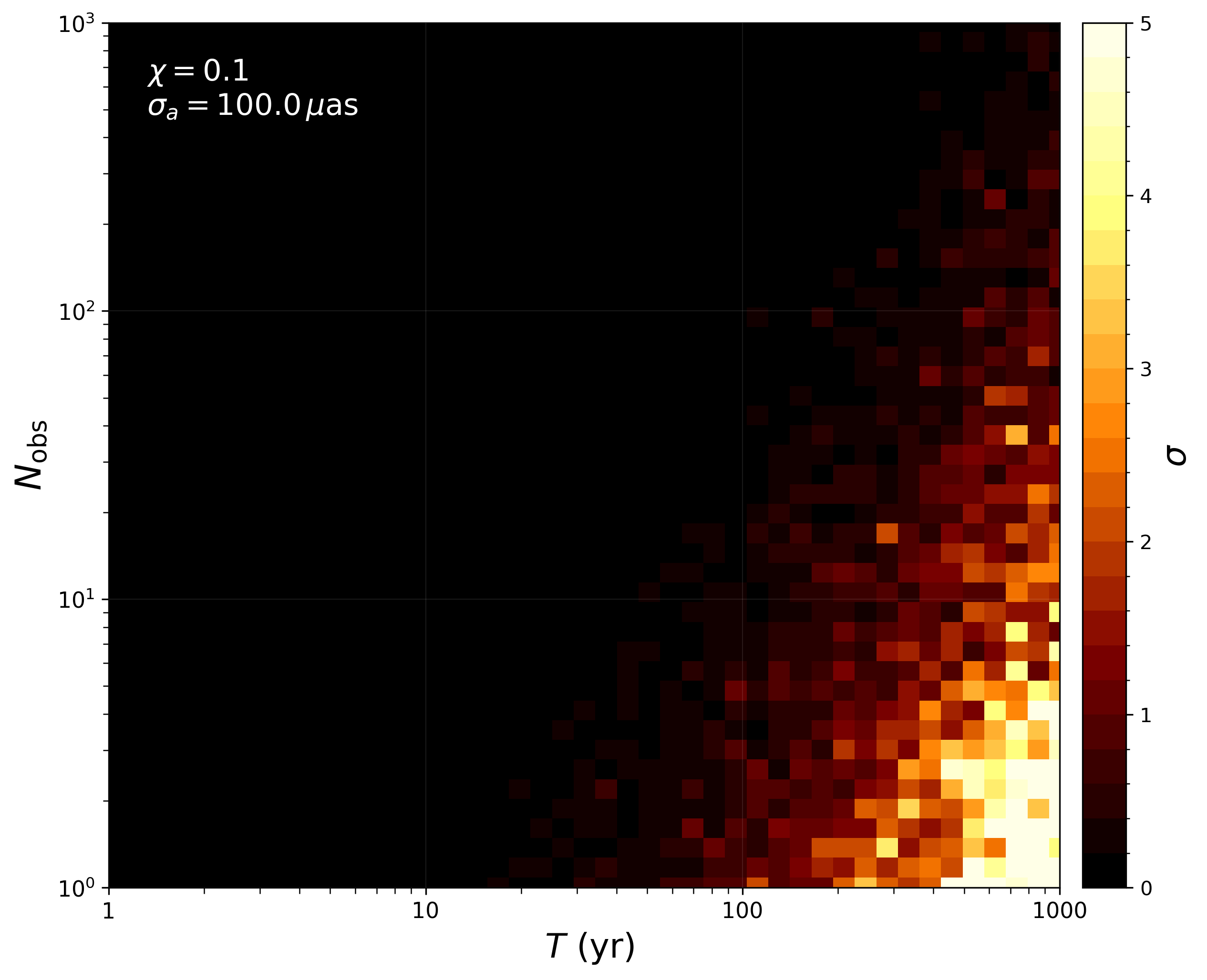}\hfill
    \includegraphics[width=0.32\textwidth]{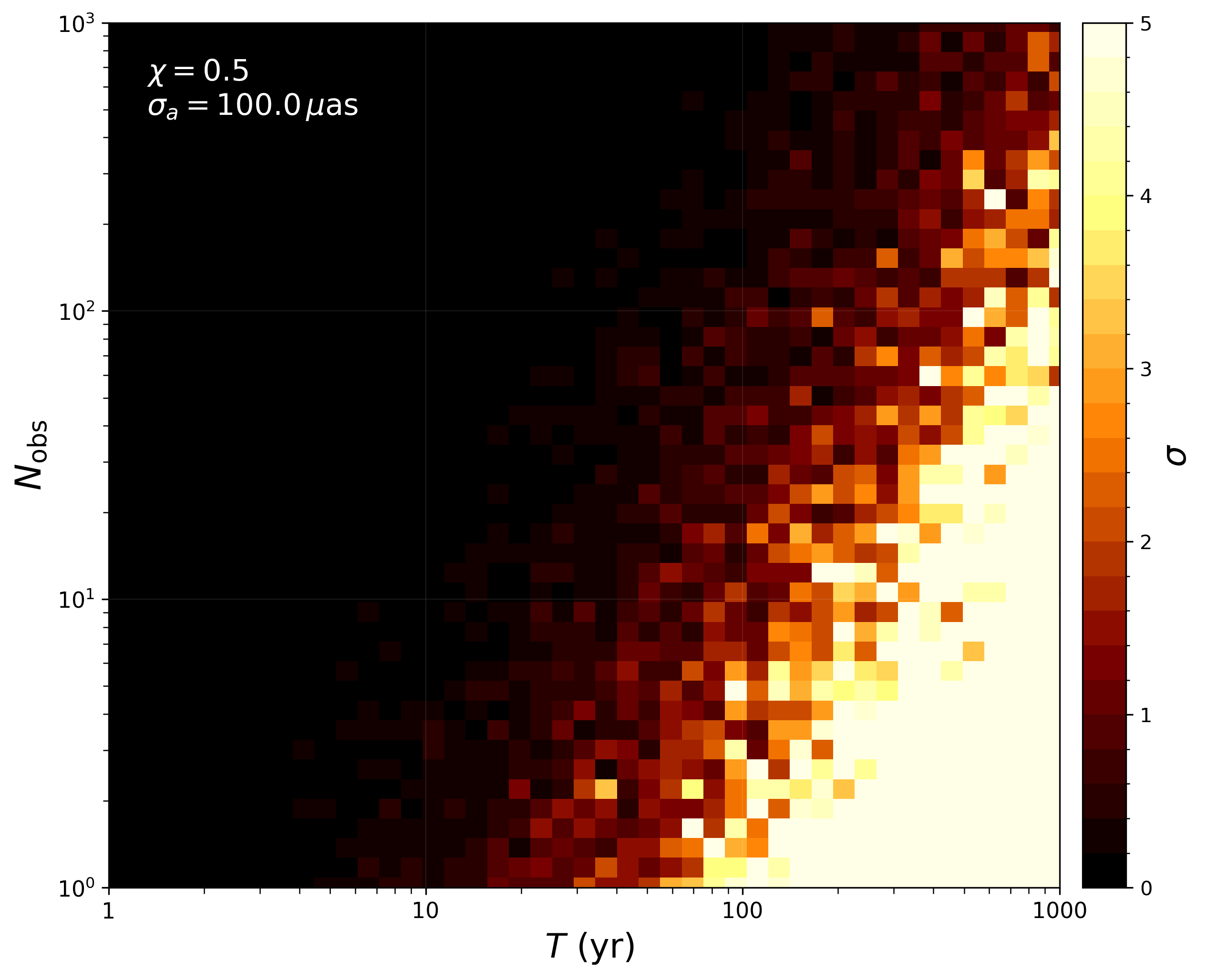}\hfill
    \includegraphics[width=0.32\textwidth]{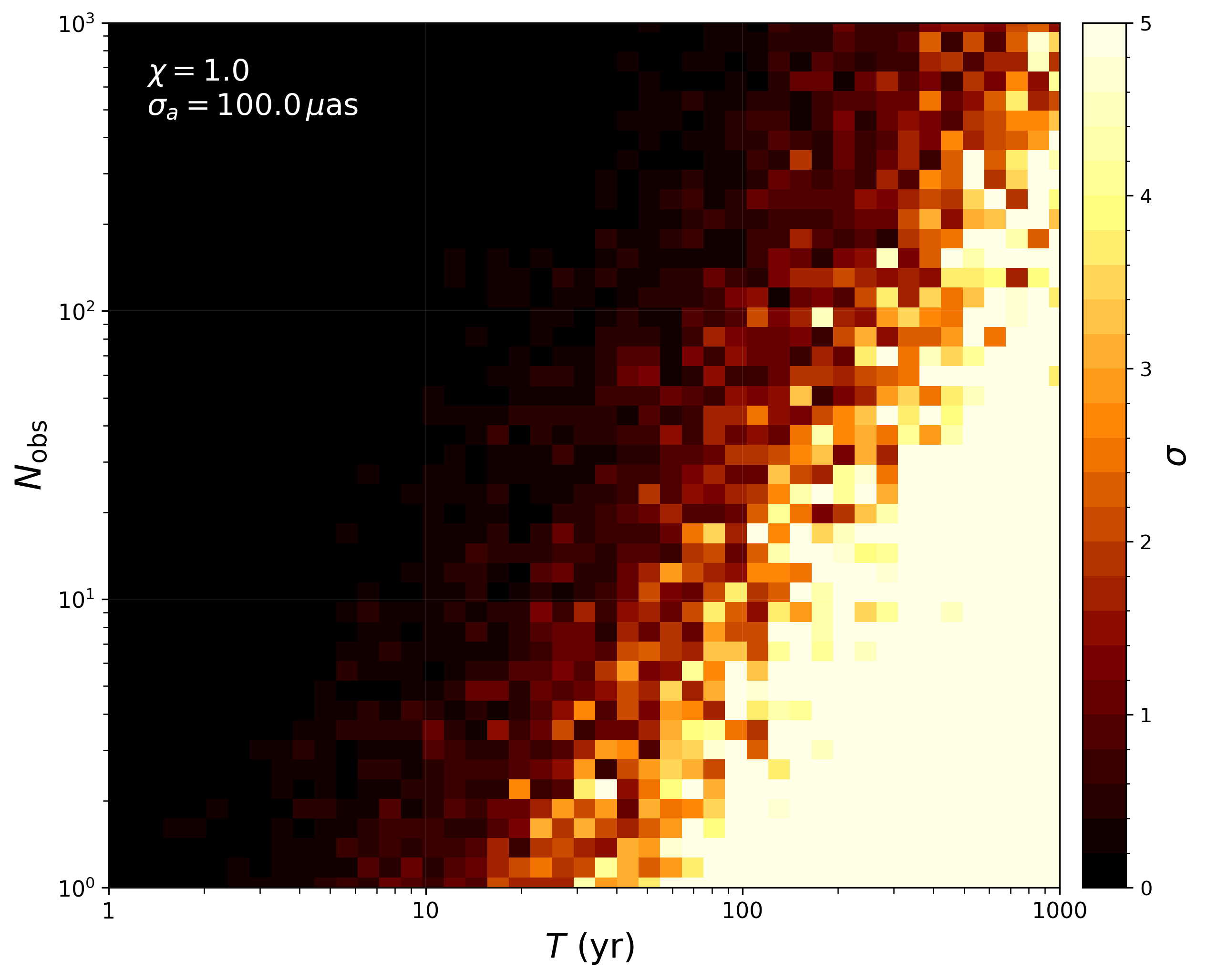}

    \caption{Contour plots for spin detection significance $\sigma$ through the orbit of S301 as a function
of the number of observations and number of years of the observing campaign. The black hole spin is
varied within $\chi$ = 0.1 - 1.0. The precision of the astrometric campaign is chosen as 10$\mu$as and 100$\mu$as.}
    \label{fig:10}
\end{figure*}

The joint constraints on orbital semi-major axis and eccentricity for astrometric accuracy of 10$\mu$as and 100$\mu$as can be obtained from equations (\ref{7}) and (\ref{8}). We use these relations to obtain the lower bound on black hole spin by varying campaign time and number of observations for S301. These bounds are obtained by taking semi-major axis of S301 as \textit{a} $\approx$ 640au and are expressed as
\begin{figure*}
    \centering
    \includegraphics[width=0.85\textwidth]{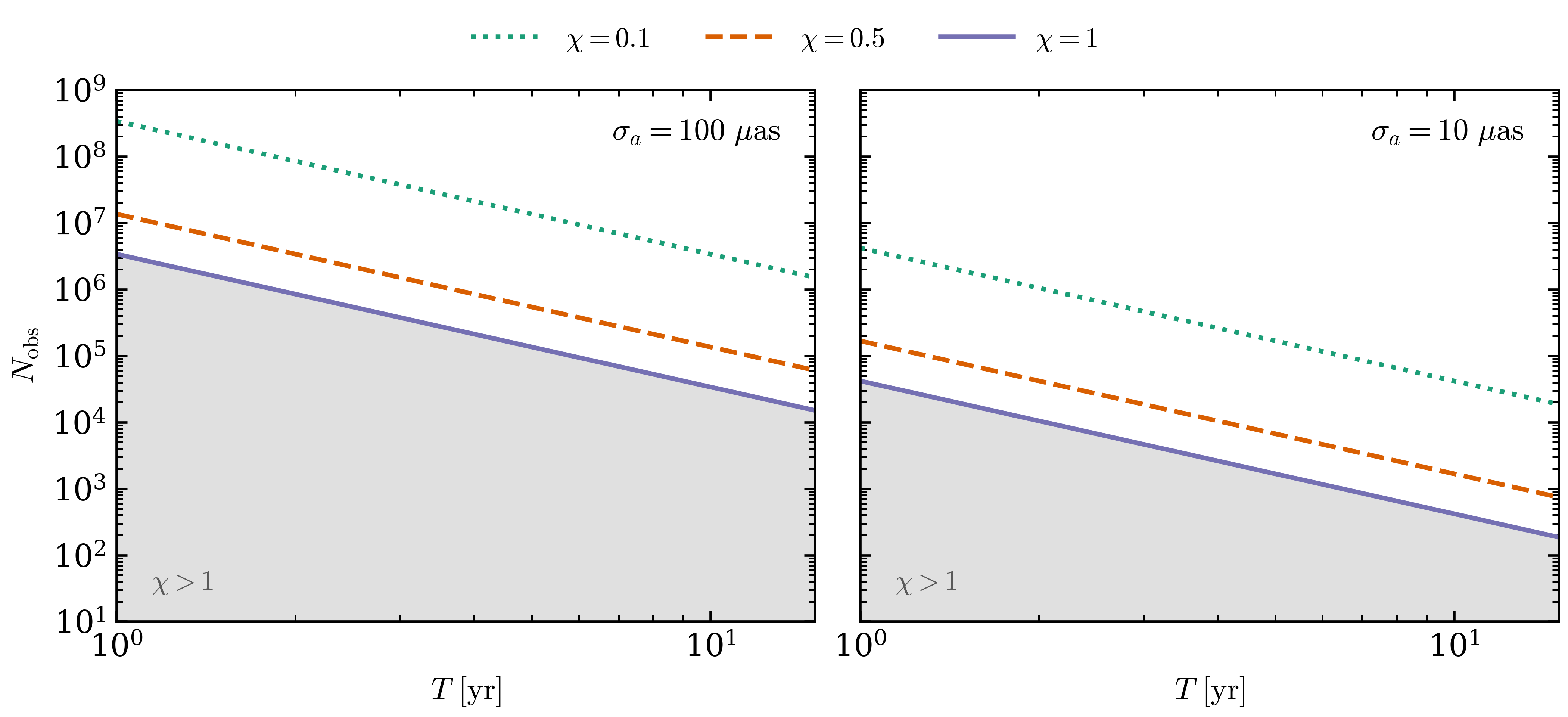}
      \caption{Contours for number of observations and campaign time required to decipher
a given minimum bound of black hole spin generated for two values of astrometric
accuracy, $\sigma_a$ = 10$\mu$as, 100$\mu$as . The minimum bounds of black hole spin are chosen as
0.1, 0.5 and 1.0.}
    \label{fig:11}
\end{figure*}

\begin{align}
\chi &\ge \frac{4.67}{
    \left(\dfrac{T}{4\,\mathrm{yr}}\right)
    \sqrt{\dfrac{N_{\mathrm{obs}}}{120}}
}
&& \text{for } \sigma_a = 10\,\mu\mathrm{as},
\\[1em]
\chi &\ge \frac{42.03}{
    \left(\dfrac{T}{4\,\mathrm{yr}}\right)
    \sqrt{\dfrac{N_{\mathrm{obs}}}{120}}
}
&& \text{for } \sigma_a = 100\,\mu\mathrm{as}.
\end{align}

For each astrometric accuracy, Figure \ref{11} shows the number of observations and campaign time required to decipher a given minimum bound of black hole spin. S301 will be able to decipher the higher side of the spin bound ($\chi$$\sim$ 1) with a few hundred observations within a time scale not much greater than a decade if astrometric accuracy of 10$\mu$as is achieved. Number of observations goes up for lower sides of the spin bound ($\chi$ $\ge$ 0.1,0.5) if the campaign duration is restricted to one or two decades.

\section{Precession induced by dark matter}
\label{sec:4}

Concentration of dark matter near the GC black hole produces dark matter particle annihilation leading to high energy radiation. Earlier indications of gamma ray emission at GeV energies \citep{Bringmann2012, Hooper2011} enhanced the interest in indirect search for dark matter physics near the GC black hole. In addition to this effect, a dark matter spike also affects the orbital
precession. Pericentre precession of test particles experiencing the gravitational potential of some dark matter distributions has been reported by \citet{Iorio2013}. Exponential dark matter profile and power-law profile have been considered to calculate the precession. A black hole growing inside a dark matter halo produces a dark matter spike  \citep{Gondolo1999}. If dark matter is made of Weakly Interacting Massive Particles (WIMPs), particle annihilation becomes possible inside the spike. Several authors have reported the possibility of constraining dark matter microphysics through annihilation near the GC region where the spike profile takes the form $\rho(r)$ $\sim$ $r^{-\gamma}$ \citep{Lacroix2015, Lacroix2017, Alvarez2021}. The spike index $\gamma$ depends on whether dark matter is pressureless (Cold Dark Matter (CDM)) or self-interacting. In this work, we consider the mass profile resulting from dark matter redistributed by adiabatic growth of the GC black hole. We investigate the magnitude of the pericentre shift induced in compact stellar orbits near the GC black hole and compare the contribution with general relativistic contributions in the case of S301. \citet{Sadeghian2013} obtained such a profile on the basis of fully general relativistic growth of the black hole in the presence of dark matter and deduced the pericentre shift of stellar orbits. The profile works for both non-self-annihilating and self-annihilating dark matter and is expressed as,

\begin{equation}
m(r) = m_0 \left(\frac{r}{r_0}\right)^q
\label{32}
\end{equation}

\begin{figure}
    \centering
    \includegraphics[width=0.49\textwidth]{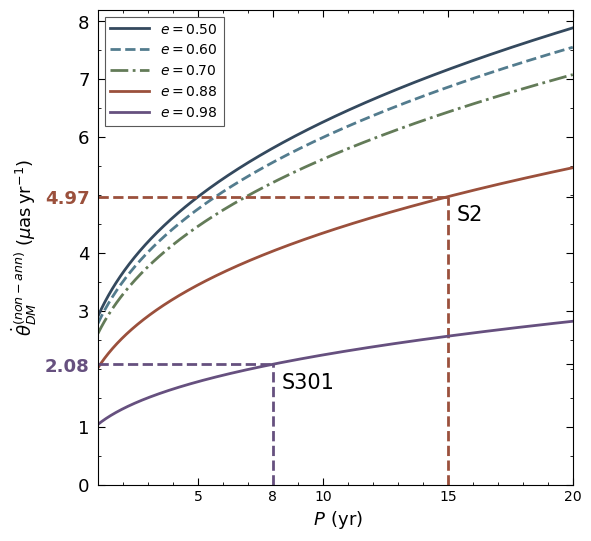}
       \caption{Astrometric shift of the pericentre with respect to
orbital period P for different eccentricities due to non-annihilating dark
matter. The orbital period is varied from 1 yr to 20 yrs.}
    \label{fig:12}
\end{figure}

\begin{figure}
    \centering
    \includegraphics[width=0.51\textwidth]{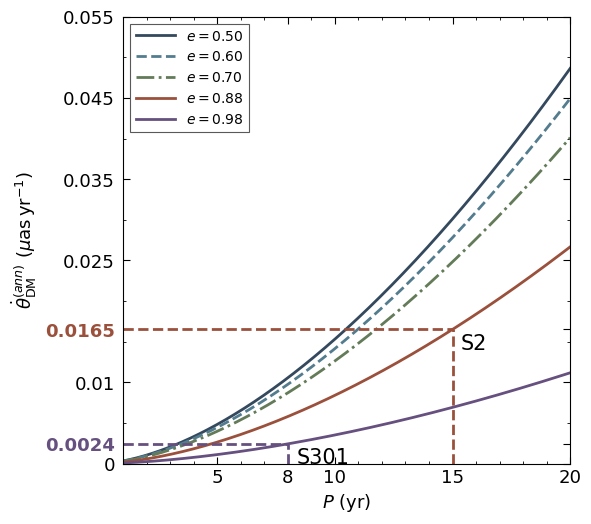}
       \caption{Astrometric shift of the pericentre with respect to
orbital period P for different eccentricities due to annihilating dark
matter. The orbital period is varied from 1 yr to 20 yrs.}
    \label{fig:13}
\end{figure}

Here $m_0$ is the dark matter mass at the scale radius $r_0$, the latter being chosen as $10R_s$ - $10^4R_s$. The profile index is q = 1 for non-self-annihilating and q = 3 for self-annihilating dark matter. The mass parameter is taken as \citep{Sadeghian2013} $m_0$ = 1000$M_{\odot}$ for q = 1 and 1$M_{\odot}$ for q = 3. These parameters determine the pericentre shift of stellar orbits. The rate of astrometric shift of the pericentre is given by,

\begin{equation}
\dot\theta_{DM}^{(non-ann)} = 6.26P^{1/3}\frac{\sqrt{1-e^2}}{1+\sqrt{1-e^2}} \mu as yr^{-1}
\label{33}
\end{equation}

\begin{equation}
\dot\theta_{DM}^{(ann)} = 3.81 \times 10^{-4}P^{5/3}\sqrt{1-e^2}\mu as yr^{-1}
\label{34}
\end{equation}

Figures \ref{fig:12} and \ref{fig:13} show the variation of the astrometric shift of the pericentre with respect to orbital period P for different eccentricities due to non-annihilating and annihilating dark matter. The orbital period is varied from 1 yr to 20 yrs. The ratios of the astrometric shift of the pericentre due to dark matter and that due to general relativistic effects (Schwarzschild precession, spin-induced (LT apsidal) precession and quadrupole precession) in the orbit of S301 are shown in Table~\ref{Table3} for both non-annihilating and annihilating dark matter. We see that there is a possibility that LT apsidal precession may be significantly swamped by non-annihilating dark matter (see details in section~\ref{sec:6}).

% Define once in the preamble.
\newcommand{\nodata}{\textemdash}

\begin{table*}
  \centering
	\caption{Ratios of astrometric shift of the pericentre due to dark matter and that due to
general relativistic effects (Schwarzschild precession, spin induced (LT apsidal)
precession and quadrupole precession) in the orbit of S301.}
	\label{Table3}
  \begin{tabular*}{\textwidth}{@{\extracolsep{\fill}}lccccccc@{}}
    \hline
    & & \multicolumn{3}{c}{$\dot\theta_{DM}$/$\dot\theta_{\chi}$}
      & \multicolumn{3}{c}{ $\dot\theta_{DM}$/$\dot\theta_{\chi^2}$} \\
    \cline{3-5}\cline{6-8}
    Nature of dark matter
      & $\dot\theta_{DM}$/$\dot\theta_{Sch}$
      & $\chi=0.1$ & $\chi=0.5$ & $\chi=1.0$
      & $\chi=0.1$ & $\chi=0.5$ & $\chi=1.0$ \\
    \hline
    \\
    Non-self-annihilating
      & 0.0066 & 1.21 & 0.24 & 0.12
                & 196.23 &7.82 & 1.96 \\
                \\
    Self-annihilating
      & 0.0000076 & 0.0014 & 0.00028 & 0.00014
                & 0.23 & 0.009 & 0.0023 \\
    \hline
  \end{tabular*}
\end{table*}

\begin{figure*}
    \centering
    \begin{minipage}[t]{0.49\textwidth}
        \centering
        \includegraphics[width=\linewidth]{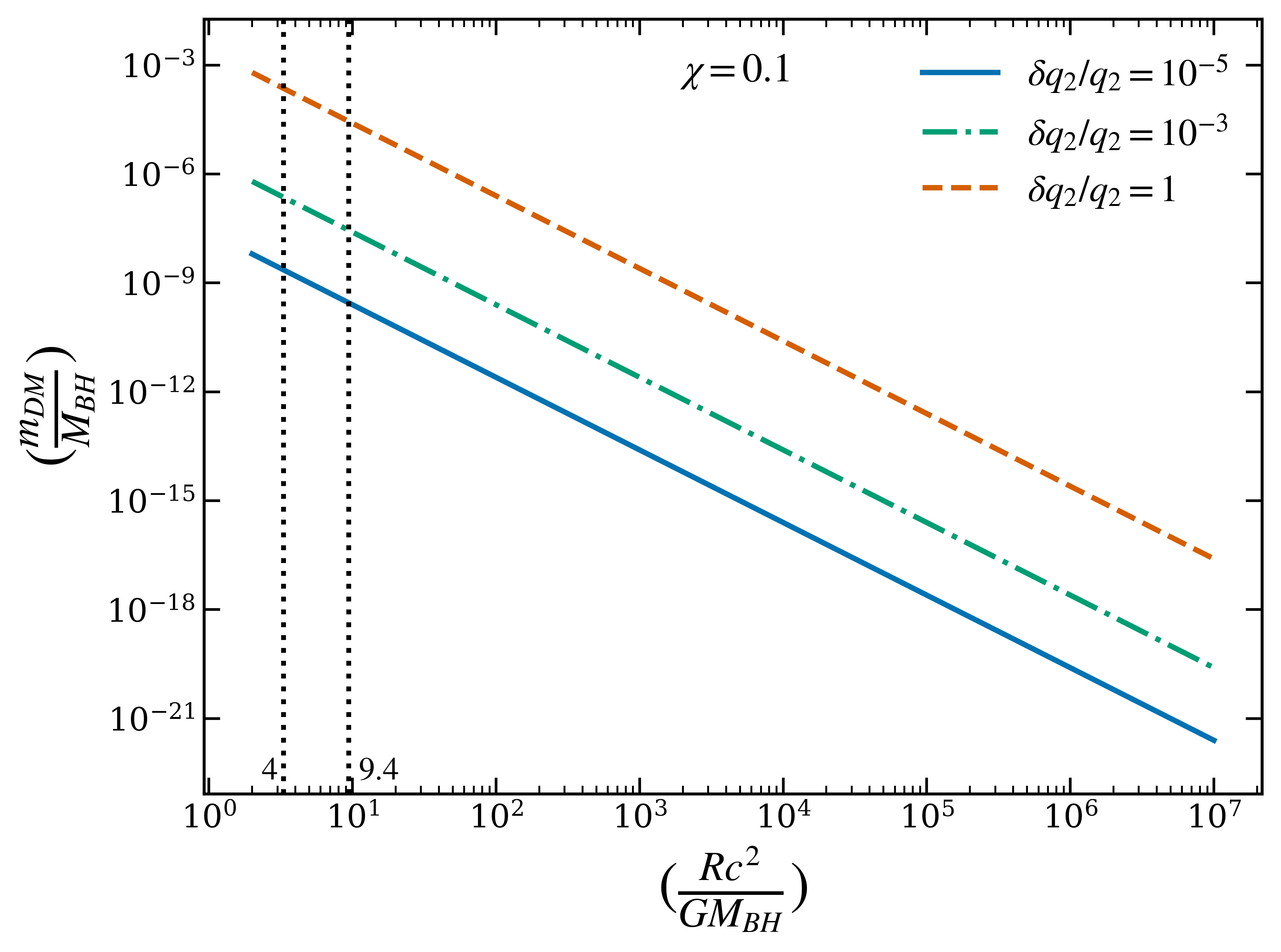}
        \textbf{(a)}\par\smallskip
            \end{minipage}\hfill
    \begin{minipage}[t]{0.49\textwidth}
        \centering
        \includegraphics[width=\linewidth]{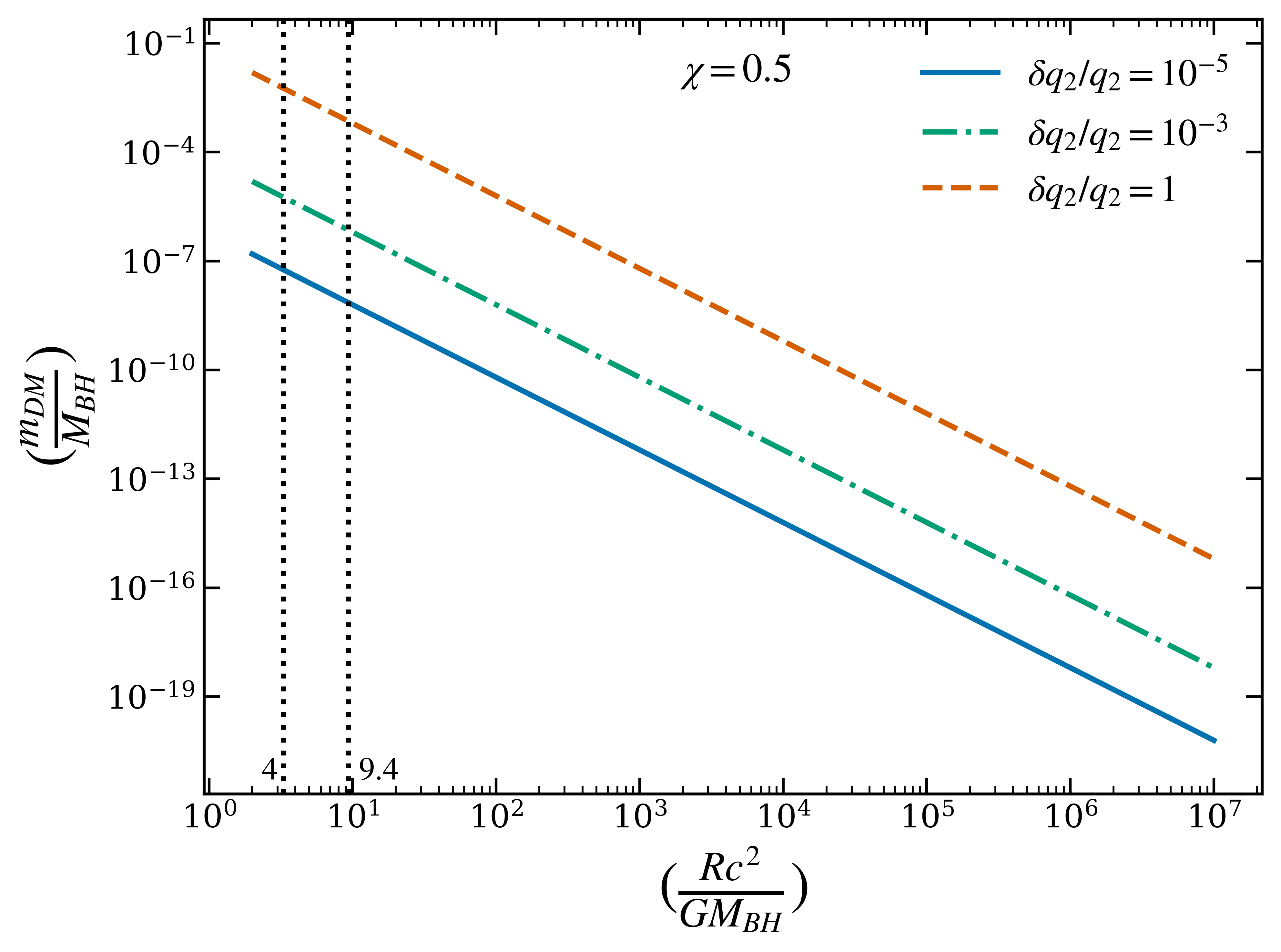}
        \textbf{(b)}\par\smallskip
          \end{minipage}\hfill
    \begin{minipage}[t]{0.49\textwidth}
        \centering
        \includegraphics[width=\linewidth]{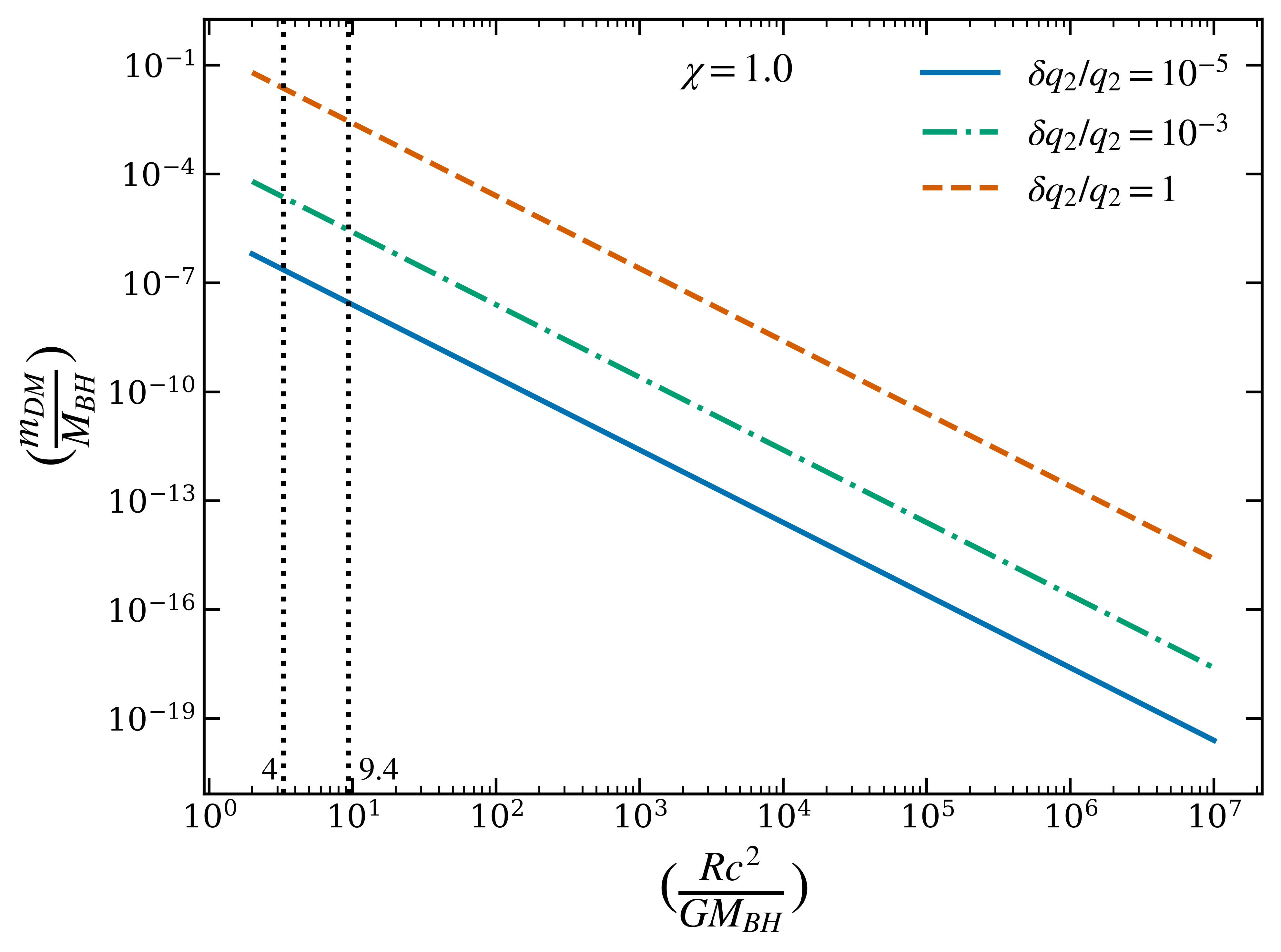}
        \textbf{(c)}\par\smallskip
            \end{minipage}
   \caption{ Dark matter mass required to produce quadrupole moment perturbation
with fractional contribution ($\delta$$q_2$/$q_2$)  of magnitude similar to those produced by
stellar mass distribution. Panels (a), (b) and (c) are for black hole spin 0.1, 0.5 and 1.0
respectively. The dark mass is parameterised by the fractional contribution to
quadrupole moment. The two vertical lines indicate the inner boundary of dark matter chosen for this work (R$c^2/GM_{BH}$ = 4) and the one obtained from analysis of S2's orbital data (R$c^2/GM_{BH}$ = 9.4).}
    \label{fig:14}
\end{figure*}

\section{Test of black hole "no-hair" theorem}
\label{sec:5}

Measurements of black hole spin and quadrupole moment are crucial for testing the “no-hair” theorem. It is expected that once sufficient astrometric and spectroscopic measurements of S301 are available, long-term tracking of its orbit will allow astronomers to estimate the quadrupole moment of the GC black hole \citep{El_Dayem2026}. Along with measurement of the spin of the hole through spin-induced precession, it will then make it possible to test the black hole “no-hair” theorem. If vacuum solutions of Einstein’s equations are axisymmetric and stationary, the multipole moments are given by bi-infinite series of scalars $M_l$ and $S_l$ which are mass moments and current moments, respectively\citep{Johannsen2010}. \citet{Hawking1972} showed that black hole spacetimes which are asymptotically flat (isolated black holes) must be axisymmetric and are described uniquely by the two moments {$M_l$,$S_l$}. In Kerr spacetime, all multipole moments of order $l$$\ge$2 are expressed in terms of $M_0$ and $S_1$, which are the mass and spin angular momentum of the black hole, respectively. The  multipole moments are locked by the constraint \citep{Geroch1970, Hansen1974}

\begin{equation}
M_l + iS_l = (ia)^l M_{BH}
\label{35}
\end{equation}

Here $a$ = J/$M_{BH}c$, being the Kerr (spin) parameter. According to this constraint, the quadrupole moment of the black hole $M_2$= $Q_2$ is simply expressed in terms of the lower-order multipoles, the mass $M_0$= $M_{BH}$ and spin of the hole, $a$ = $S_1$/$M_{BH}$. In terms of dimensionless spin parameter $\chi$ = $ac^2$/$GM_{BH}$, this relation is expressed as

\begin{equation}
Q_2 = - \frac{G^2M^3_{BH}}{c^4}\chi^2
\label{36}
\end{equation}

The quadrupole-induced precession of S301 calculated in section 2 is based on the assumption of the validity of the “no-hair” theorem, $q_2$ = - $Q_2c^4$/$G^4M^3_{BH}$ =$\chi^2$, $q_2$ being the dimensionless quadrupole moment \citet{Thorne1980}. Here we discuss the challenges in testing the theorem. These challenges prevail even after precision measurement of the spin of the black hole.

\begin{figure}
    \centering
    \includegraphics[width=0.49\textwidth]{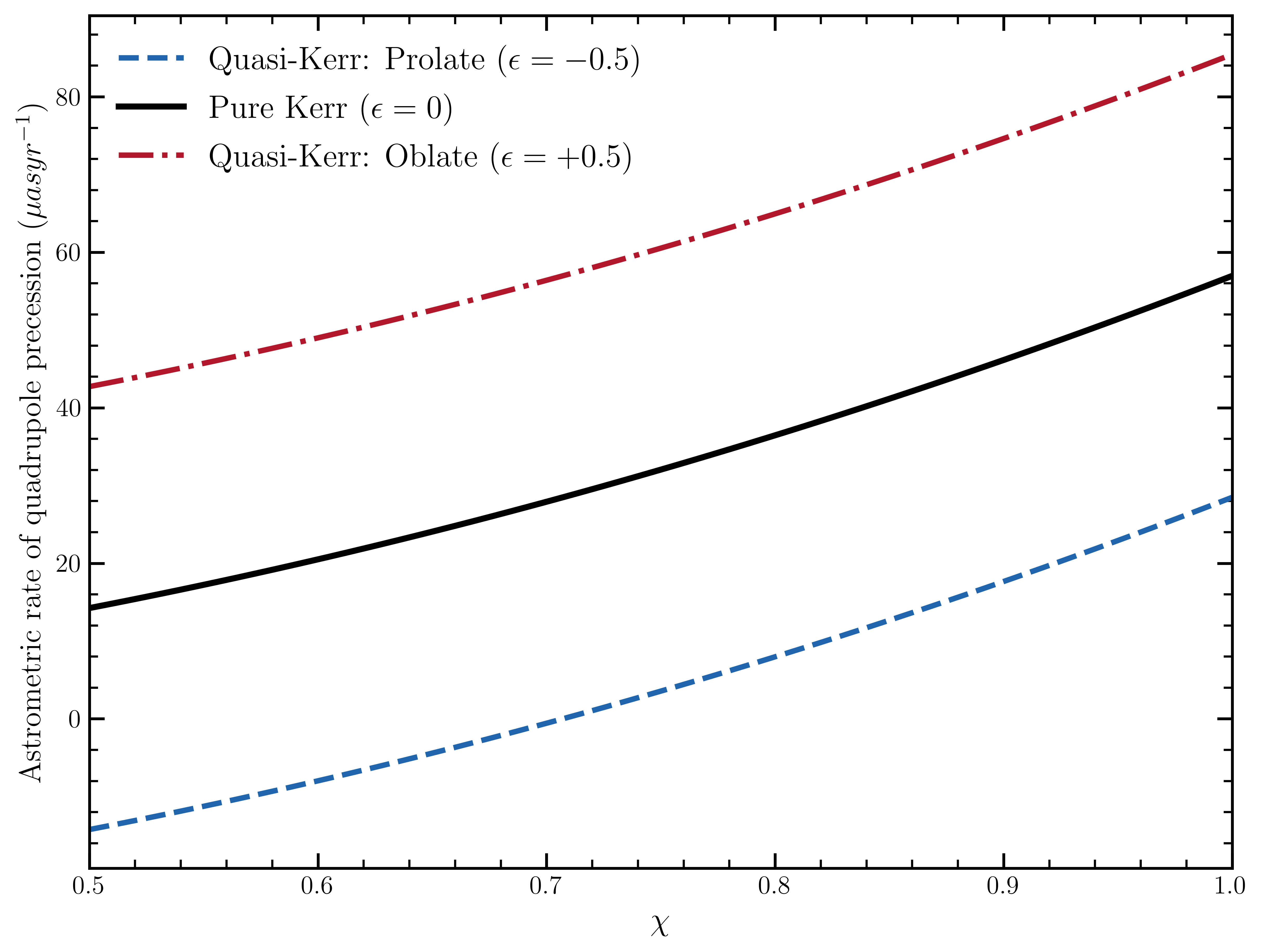}
       \caption{Quadrupolar precession of S301 in Kerr and quasi-Kerr spacetime with
respect to black holes spin.}
    \label{fig:15}
\end{figure}

\subsection{Effect of dark mass close to the black hole}

The spacetime quadrupole may be apparently changed in the presence of dark mass near the black hole. If $m_{DM}$ is the amount of dark mass situated at a distance $R$ from the hole the quadrupole moment is corrected as \citep{Will2008}

\begin{figure*}
    \centering
    \begin{minipage}[t]{0.49\textwidth}
        \centering
        \includegraphics[width=\linewidth]{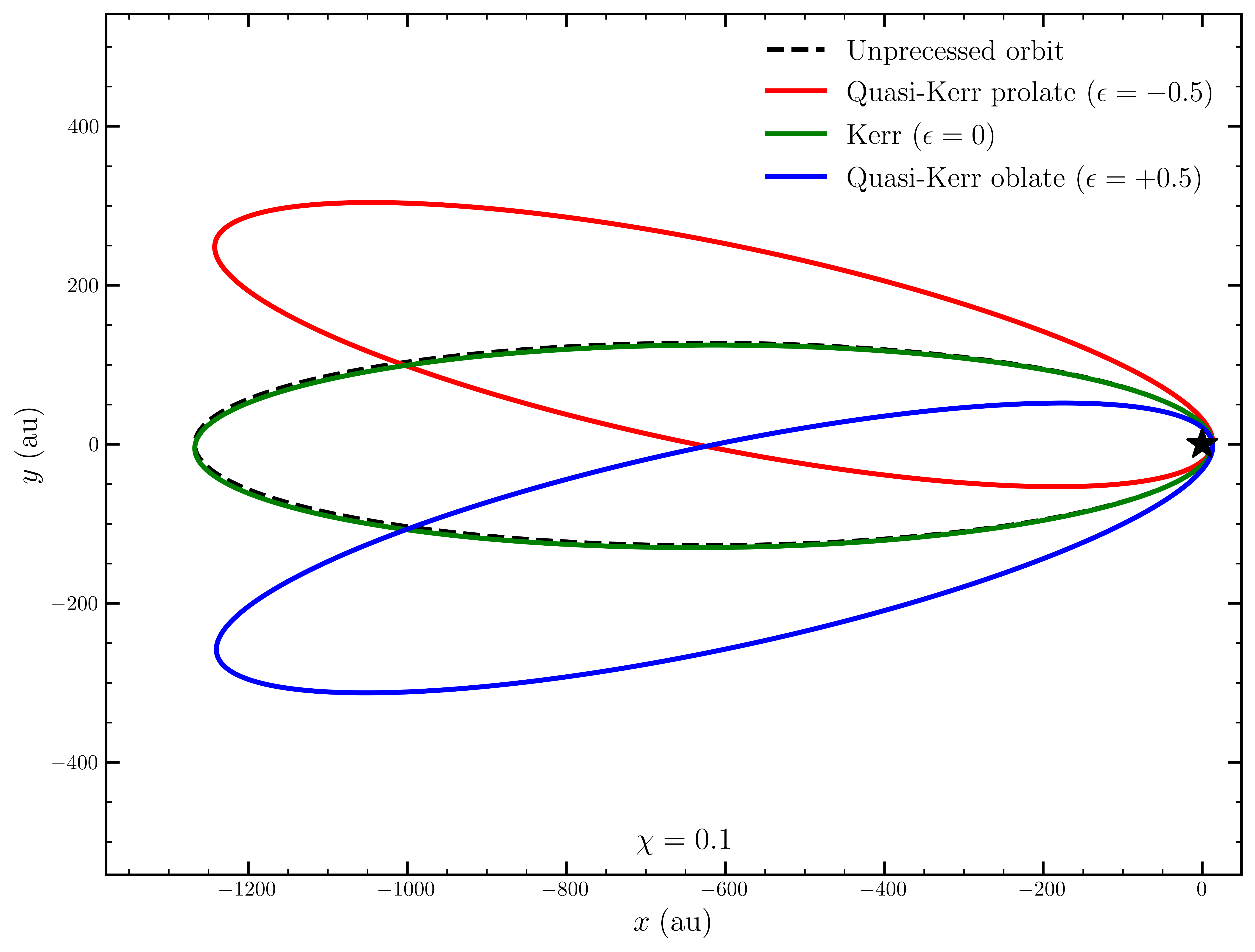}
        \textbf{(a)}\par\smallskip
            \end{minipage}
             \begin{minipage}[t]{0.49\textwidth}
        \centering
        \includegraphics[width=\linewidth]{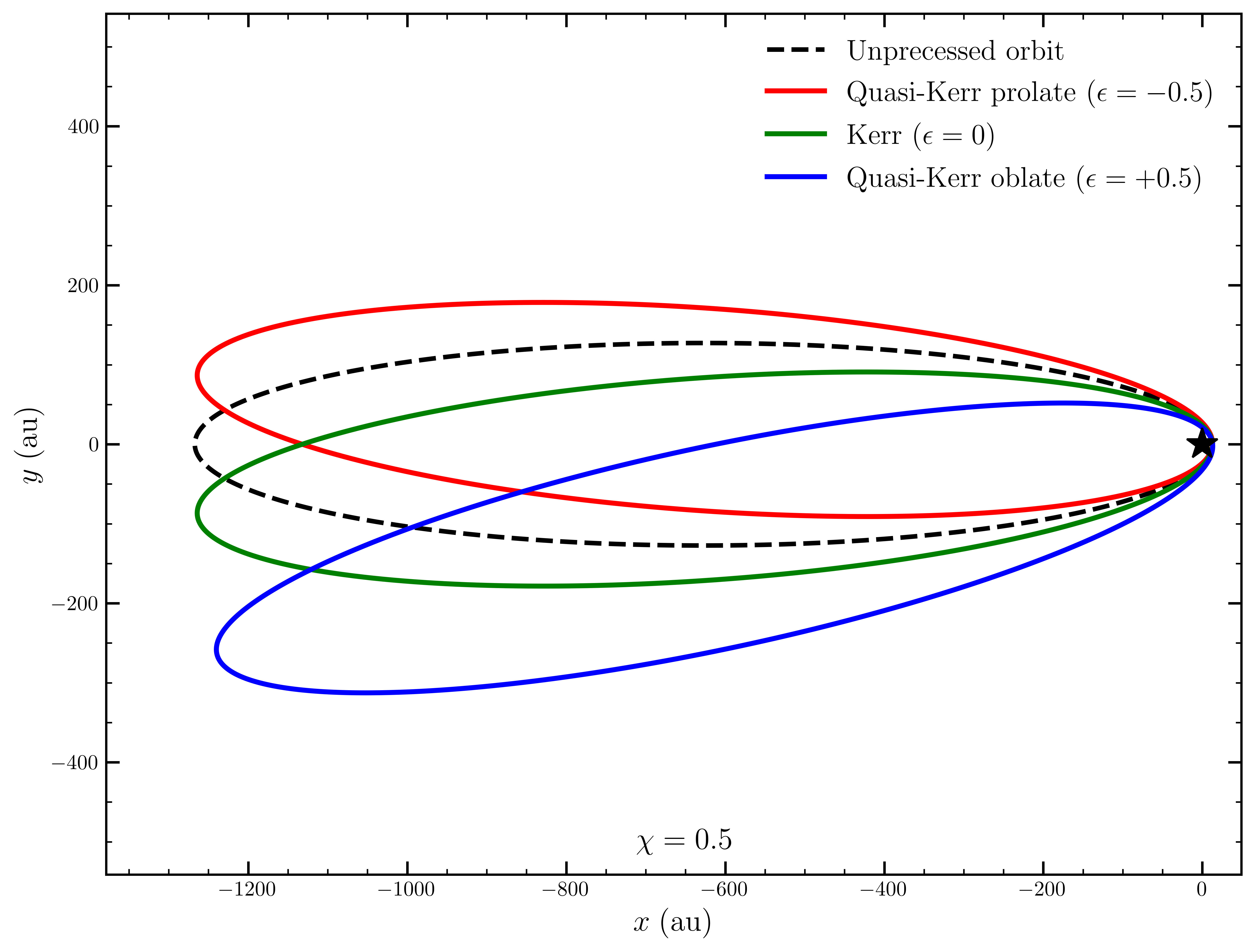}
        \textbf{(b)}\par\smallskip
          \end{minipage}
   \caption{Quadrupolar precession of the orbit of S301 for Kerr and quasi -Kerr geometry. The black
hole spin values are taken as $\chi$ = 0.1(panel(a)), 0.5(panel(b)).}
    \label{fig:16}
\end{figure*}

\begin{equation}
\tilde q_2 = \chi^2 + \left(\frac{m_{DM}}{M_{BH}}\right)\left(\frac{Rc^2}{GM_{BH}}\right)^2
\label{37}
\end{equation}

The fractional contribution $\frac{\delta q_2}{q_2}$ = $(\tilde q_2 - q_2)$/$q_2$ to the quadrupole moment represents the  accuracies with which the black hole quadrupole moment can be measured using the orbit of S301. \citet{Psaltis2016} reported the fractional contribution to the quadrupole arising from stellar mass distribution as $\frac{\delta q_2}{q_2}$ = $10^{-5}$ - 1, depending on the steepness of the distribution (see Figure~\ref{fig:1} of their paper). We make the assumption that the dark mass distribution near the GC black hole produces a fractional contribution to the spacetime quadrupole of the same order of magnitude as that of the stellar mass profile. This allows us to estimate the amount of dark mass to be present at a given location (R). We choose the inner boundary of the dark mass as $R$ = 2$R_s$, where the dark matter mass approaches to zero. This is as per the theory of formation of a dark matter spike \citep{Sadeghian2013}. It corresponds to $\frac{Rc^2}{GM_{BH}}$ = 4. However, an analysis of orbital data of S2 in the presence of a dark matter spike near the GC black hole shows that the inner boundary of the dark matter distribution is at $\frac{Rc^2}{GM_{BH}}$ = 9.4\citep{Nampalliwar2021}. We extend the dark mass up to a few tens of pc. This corresponds to $\frac{Rc^2}{GM_{BH}}$ $\approx$ $10^8$. For a given spin, we estimate the dark mass-to-black-hole mass ratio $(m_{DM}$/$M_{BH})$ at different locations of the spike matter for $\frac{\delta q_2}{q_2}$ = $10^{-5}$ - 1. This gives us the amount of dark mass required to produce the same amount of quadrupole perturbation as that of the stellar mass distribution. It is shown in Figures \ref{fig:14} for spin parameter $\chi$ = 0.1, 0.5 and 1.0. We erect two vertical lines at $\frac{Rc^2}{GM_{BH}}$ = 4 and 9.4 for displaying the innermost location of dark matter expected from theory and S2's orbital data.

It is seen that for a maximally spinning black hole, the amount of dark mass required to
produce the desired quadrupole correction at a given location is two orders of magnitude
larger than that required for a slowly spinning black hole. If one relaxes our assumption $(\delta q_2/q_2)_{DM}$ = $(\delta q_2/q_2)_*$ and considers quadrupole perturbations due to dark matter as a fraction $\eta$ of stellar perturbations $(\eta < 1)$, then the ratio $m_{DM}/M_{BH}$ becomes smaller by the factor $\eta$

\begin{equation}
\frac{m_{DM}}{M_{BH}} = \chi^2 \left(\frac{Rc^2}{GM_{BH}}\right)^{-2}\eta \left(\frac{\delta q_2}{q_2}\right)
\label{38}
\end{equation} 

With this, even a small amount of dark mass becomes eligible to produce a quadrupole perturbation for a maximally spinning black hole.

\subsection{What if spacetime is not Kerr ?}

The spacetime metric near a black hole may deviate from the Kerr solution. There are occasional speculations which advocate for the possibility that the central object  of our Galaxy may be an exotic object such as a boson star \citep{Friedberg1987} or a gravastar \citep{Mazur2023}. Secondly, in the strong-field regime, the fundamental theory of gravity may be entirely different from GR. The vacuum solution of alternative theories might not be Kerr \citep{Yunes2009}. In these cases, the problem in understanding the black hole quadrupole arises from purely geometrical reasons. \citet{Glampedakis2006} obtained an independent quadrupole moment and parameterised a potential departure from the Kerr quadrupole moment. It defines quasi-Kerr spacetime. It is expressed in terms of a deviation parameter $\epsilon$ as \citep{Johannsen2010}

\begin{equation}
Q_{2(quasi-Kerr)} = - \frac{G^2M^3_{BH}}{c^4}(\chi^2+\epsilon)
\label{39}
\end{equation}

In terms of the dimensionless quadrupole moment, it becomes

\begin{equation}
q_{2(quasi-Kerr)} = (\chi^2+\epsilon)
\label{40}
\end{equation}

The quadrupolar correction is a vacuum solution of Einstein’s field equations in the low-spin limit \citep{Johannsen2010} and is expressed as

\begin{equation}
g^{quasi-Kerr}_{ab} = g_{ab}^{Kerr} + \epsilon h_{ab}^{quasi-Kerr}
\label{41}
\end{equation}

$\epsilon$ = 0 represents pure Kerr spacetime. If $\epsilon$ $\neq$ 0, it means that the object around which the metric is studied (here the Galactic Centre) is not a general relativistic black hole. Within the theory of general relativity, it may represent an exotic object \citep{Collins2004}. On the other hand, if the object still has an event horizon, then $\epsilon$ $\neq$ 0 means a violation of the black hole “no-hair” theorem. Modifying the spacetime in this manner produces observable changes which have been
appreciated for quite a long time. Particularly interesting is the effect of quadrupolar correction on the asymmetry of the shape of the black hole shadow \citep{Johannsen2010b}. The magnitude of asymmetry is a direct test of the black hole “no-hair” theorem. Effect of quasi-Kerr spacetime with prolate ($\epsilon$ < 0) and oblate ($\epsilon$ > 0) geometry on the shadow of the GC black hole has been analysed by \citet{Broderick2014}. Following \citet{Johannsen2010}, we consider the values $\epsilon$ = -0.5 and +0.5, which were used in the forecast for testing the “no - hair” theorem through asymmetry of the GC black hole shadow. The quadrupolar precession of S301 is shown in Figure \ref{fig:15} for Kerr spacetime ($q_2$ = $\chi^2$) and prolate and oblate quasi-Kerr spacetime. It is calculated by the replacement $\chi^2$ $\rightarrow$ $\chi^2$ + $\epsilon$ in Equation~\ref{14}. Since the quasi-Kerr parametrisation is used for low black hole spin, we plot the variation of corrected quadrupole precession for the spin range $\chi$ = 0.1 -  0.5.

We find that quadrupolar precession of the orbit of S301 lies above and below the Kerr value depending on whether spacetime is oblate or prolate. The precession of the orbit of the star in Kerr and quasi-Kerr geometry for the two spin values $\chi$ = 0.1,0.5 is shown in Figure\ref{fig:16}.

\subsection{Influence of higher dimensions}

Apart from these two effects, quadrupolar precession in excess of the “no-hair” curve $q_2$ = $\chi^2$ can also be caused by the effect of higher dimensions. If our universe is a 3-brane embedded in a five-dimensional anti-de Sitter space as suggested in the Randall-Sundrum gravity theory \citep{Randall1999}, then gravitational collapse of matter on the brane gives rise to braneworld black holes \citep{Chamblin2000, Dadhich2000}. These are black holes with extended horizons. Examples are black strings, black rings and black p-branes \citep{Emparan2008}. One interesting consequence of higher-dimensional gravity is the electric projection of the five-dimensional bulk Weyl tensor onto the brane \citep{Dadhich2000}. The effective Einstein equation on the vacuum brane ($T_{ab}^{(brane)}$ = 0)takes the form

\begin{equation}
R_{ab}^{(brane)} - \frac{R^{(brane)}}{2} g_{ab}^{(brane)} = - E_{ab}
\label{42}
\end{equation}

Here $E_{ab}$ = $\tilde C_{abcd}n^cn^d$  is the projection of the bulk Weyl tensor $\tilde C$ on the brane and $n^c$ is
a spacelike unit normal vector to the brane. The rotating black hole solution on the brane is endowed with a tidal charge $Q$ and is expressed as \citep{Zi2024}

\begin{equation}
\begin{split}
ds^2 = -\frac{\Delta_Q}{\Sigma}(dt-asin^2\theta d\phi)^2 + \frac{sin^2\theta}{\Sigma}[(r^2+a^2)d\phi -adt]^2\\
+ \frac{\Sigma}{\Delta_Q}dr^2 + \Sigma d\theta^2
\label{43}
\end{split}
\end{equation}

Here $\Sigma$ = $r^2$ + $a^2cos^2\theta$, $\Delta_Q$ = $r^2$ - $2mr$ +$a^2$ +$Qm^2$ and $m$ = $GM_{BH}/c^2$. For $Q$ > 0 and $Qm^2$ = $Q^2_{KN}$, the metric reduces to the Kerr-Newman black hole solution with $Q_{KN}$ being the electric charge of the hole. The main interesting feature of extra dimensions is the existence of negative tidal charge $Q$ < 0, which is impossible in general relativity \citep{Dadhich2000}. The location of the event horizon of the rotating braneworld black hole is given by root of the equation $\Delta_Q$ = 0 which is

\begin{equation}
r_{\pm} = m \pm \sqrt{m^2-a^2-Qm^2}
\label{44}
\end{equation}

Clearly, the horizon exists if
\begin{equation}
a^2 + Qm^2 \le m^2
\label{45}
\end{equation}

Thus we define a parameter $Q_{crit}$ as
\begin{equation}
Q_{crit} = 1- \frac{a^2}{m^2} = 1 - \chi^2
\label{46}
\end{equation}

\begin{figure*}
    \centering
    \begin{minipage}[t]{0.49\textwidth}
        \centering
        \includegraphics[width=\linewidth]{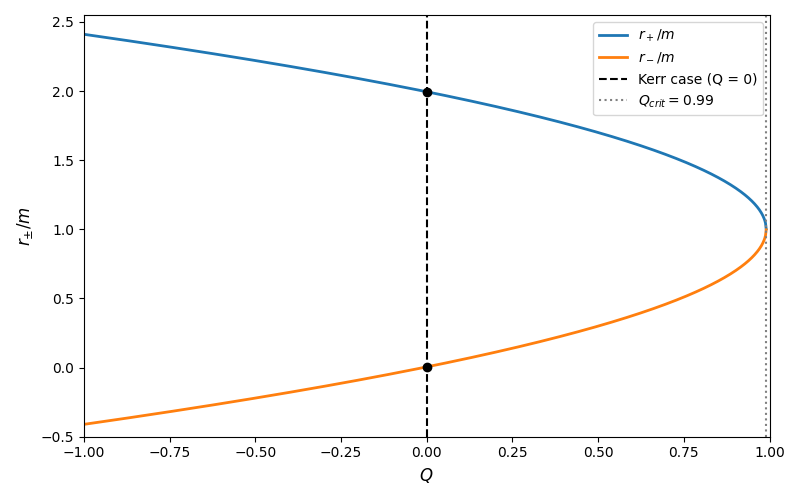}
        \textbf{(a)}\par\smallskip
            \end{minipage}\hfill
    \begin{minipage}[t]{0.49\textwidth}
        \centering
        \includegraphics[width=\linewidth]{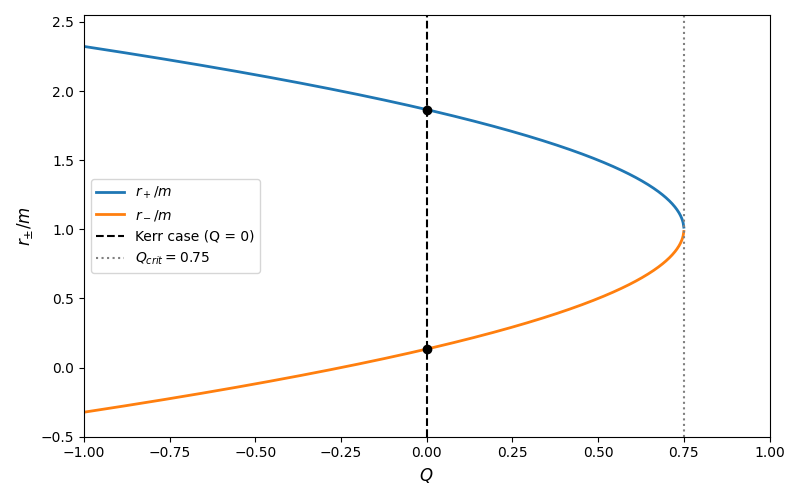}
        \textbf{(b)}\par\smallskip
          \end{minipage}\hfill
    \begin{minipage}[t]{0.49\textwidth}
        \centering
        \includegraphics[width=\linewidth]{Q_Crit_0.1}
        \textbf{(c)}\par\smallskip
            \end{minipage}
   \caption{ Variation of horizon radii in dimensionless measure $(r_{\pm}/$m$)$ with tidal charge $Q$
for black hole spin $\chi$ = 0.1 (panel(a)), 0.5(panel(b)) and 1(panel(c)).}
    \label{fig:17}
\end{figure*}

The critical Q values for a few spins ($\chi$ = 0.1, 0.5, 1) can be observed in Figure \ref{fig:17}. The
values decrease with an increase in the spin, and for the extremal case ($\chi$ = 1) the critical value
goes to $Q_{crit}$ = 0. It is observed that as Q increases, the inner ($r$-) and outer ($r$+) horizon
radii approach each other. At Q = $Q_{crit} $, both the horizons coincide to give a double root.
Beyond the critical value, no real roots of $\Delta_Q$ = 0 exist, and such values give rise to naked
singularities.

Let us define a parameter $\Delta r_\pm$, which measures the deviation of the braneworld horizon from
that of the Kerr horizon.

\begin{equation}
\Delta r_{\pm} = r_{\pm}^{brane} - r_{\pm}^{Kerr}
\label{47}
\end{equation}

Table~\ref{Table4} gives a comparison of the deviation for each value of spin as we change tidal charge values.

\begin{figure*}
    \centering
    \includegraphics[width=1.0\textwidth]{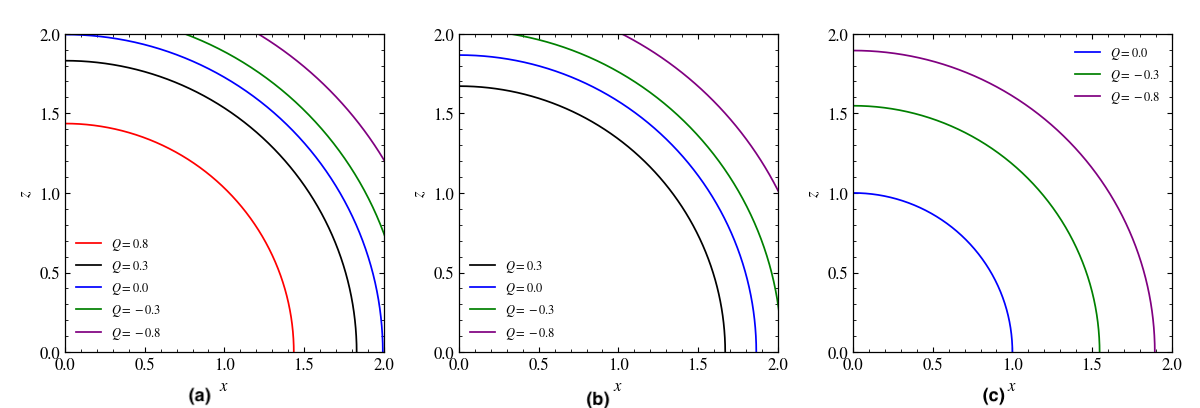}
       \caption{Event horizon for the braneworld black hole in the xz-plane for spin 0.1 (panel
(a)), 0.5 (panel (b)) and 1 (panel (c)), respectively. For certain positive values of Q, we
observe a naked singularity (absent in the plot) for spin 0.5 and 1.}
    \label{fig:18}
\end{figure*}

\begin{table}
	\centering
	\caption{Deviation of horizon radii of the braneworld black hole from those of Kerr black hole with varying spin.}
	\label{Table4}
	\begin{tabular}{lccr} % four columns, alignment for each
		\hline
		$Q$  &$\Delta r$ $(\chi = 0.1)$ & $\Delta r$ $(\chi = 0.5)$ &$\Delta r$ $(\chi = 1.0)$ \\
		\hline
		-1 & $\pm$0.4157 & $\pm$0.4569 & $\pm$1.0000\\ 
		-0.75 & $\pm$0.3241 & $\pm$0.3587& $\pm$0.8660\\ 		
		-0.5 & $\pm$0.2257 & $\pm$0.2520 & $\pm$0.7071\\ 		
		-0.25 & $\pm$0.1186 & $\pm$0.1340 & $\pm$0.5000\\ 
		0 & 0.0000 & 0.0000 & 0.0000\\ 		
		0.25 & $\mp$0.1348 & $\mp$0.1590 & No real roots\\ 
		0.5 & $\mp$0.2950 & $\mp$0.3660 & No real roots\\ 
		0.75 & $\mp$0.5051 & $\mp$0.8660 & No real roots\\ 
		1 & No real roots& No real roots & No real roots\\ 						
		\hline
	\end{tabular}
\end{table}
From Table~\ref{Table4}, it is evident that the deviation from the Kerr horizon increases (or decreases) with an increase in spin, but decreases (or increases) with the increase in tidal charge depending on the inner and outer horizons. Also, a higher spin value restricts a positive value of $Q$. Thus, different combinations of spin and the tidal charge $Q$ could produce similar horizon radii, as can be observed in Figure \ref{fig:18}.

If the black hole is extremal
\begin{equation}
a^2 =m^2(1 - Q)
\label{48}
\end{equation}
In terms of the dimensionless spin parameter, the spin is
\begin{equation}
\chi^2 = (1-Q)
\label{49}
\end{equation}

If $Q$ < 0, this indicates the existence of a horizon even for $\chi$  > 1. Therefore, a negative tidal charge can preserve the cosmic censorship hypothesis even for spin greater than unity. If the GC black hole carries negative tidal charge and is extremal, this enhances the effective spin of the hole. Any additive perturber to the measurement of quadrupole-induced precession will, therefore, be degenerate with spin enhancement due to the effect of braneworld gravity.
 
\section{Results and Discussion}
\label{sec:6}

In this work we have taken the compact orbit of the newly discovered star, S301, encircling the Galactic Centre (GC) black hole as a probe of general relativistic effects and the black hole "no - hair" theorem. The orbit with a pericentre distance of 13au, an eccentricity of 0.9825 and a period of 8.7 years is expected to be a novel probe of the spin and quadrupole moment of the black hole. However, there are serious perturbers while we try to extract the spin-induced effects on the orbit of S301. These perturbers may be an unknown mass distribution near the black hole or some new gravitational effects. We have studied Schwarzschild, Lense -Thirring (LT) (apsidal and nodal) and quadrupole-induced precession of the orbit of S301. Contamination to relativistic nodal precession arising from an embedded, crossing and interior quadrupole disk of unknown matter has been calculated for uniform and Mestel-type disks. Challenges, thereby, to extract the relativistic nodal precession of S301 are highlighted.  We present spin detection significance with respect to the number of astrometric observations and time of observing campaigns for instruments having astrometric accuracies of 10$\mu$as and 100$\mu$as. Contamination to general relativistic precession of the orbit of S301 arising from non-self-annihilating and self-annihilating dark matter near the black holes is calculated. Finally, we discuss the challenges in testing the black hole "no-hair" theorem brought by dark mass distribution, deviation from Kerr geometry and the influence of higher dimensions. The significant findings are discussed below.

An elementary analysis shows that at a fixed eccentricity and black hole spin, reducing the orbital period from 10 years to 1 year results in a reduction of the time scale of LT apsidal precession by two to three orders of magnitude. For S301-like eccentricity ($\sim$ 0.98), the LT apsidal (frame-dragging) precession time scale is of the same order for moderate and extreme black hole spin (72124 years for spin $\chi$= 0.5  and 36062 years for spin $\chi$ = 1.0 ) (see Figure~\ref{fig:2}). The rate of astrometric shift of the orbit caused by the frame-dragging effect is relatively weak at low to moderate eccentricities, followed by a pronounced enhancement at higher eccentricities. A highly eccentric orbit can produce a larger astrometric signature even around a moderately rotating black hole than a less eccentric star orbiting a maximally rotating black hole (see Figure \ref{fig:3}). This behaviour is attributed to the decreasing pericentre distance with increasing eccentricity at a fixed orbital period, allowing stars to experience stronger frame -dragging effects in the vicinity of the black hole. Consequently, stars with shorter orbital periods and higher eccentricities provide the most favourable orbital configurations for probing the spin of the GC black hole. Although the complete precession timescales exceed typical observational baselines, the cumulative precession over successive orbital revolutions may provide a measurable signature of frame-dragging effects through sufficiently precise astrometric observations.

Rate of Schwarzschild astrometric shift of S301's orbit is 310.88$\mu as yr^{-1}$. This is around 11 times larger than that of S2's orbit (see Figure \ref{fig:4}). The LT apsidal precession of S301 increases from 1.68$\mu as yr^{-1}$ to 16.8$\mu as yr^{-1}$ as the black hole spin increases from $\chi$ = 0.1 to $\chi$ = 1.0. Clearly, the LT apsidal precession of S301 is of the same order as that of Schwarzschild precession of S2. For all possible black hole spin values, the LT precession of S301 is 30 times larger than that of S2 (see Figure \ref{fig:5}). Quadrupole-induced precession of S301 is 90 times larger than that of S2. However, the quadrupolar astrometric shift of the star occurs at the rate of only 1$\mu as yr^{-1}$ even for a maximally spinning black hole (Figure  \ref{fig:6}). For a maximally spinning black hole, Figures \ref{fig:7} and \ref{fig:8} show the ratio of spin-induced precession rates to the 1PN and 2PN Schwarzschild precession rates for stellar orbits with semi-major axes (100 – 1000) au and eccentricities 0.1 - 0.98. The LT apsidal rate increases relative to the 1PN Schwarzschild rate towards compact and high-eccentricity orbits. However, the effect is not very pronounced. For S301, LT apsidal rate is only 5.4 \% of the 1PN Schwarzschild rate (Figure \ref{fig:7}(a)). Although the ratio of LT apsidal rate to 2PN Schwarzschild rate shows opposite behaviour with respect to changes in size and orbital eccentricity, the LT apsidal rate of S301 remains larger than the 2PN Schwarzschild rate by a factor of around 7 (Figure \ref{fig:7}(b)). Quadrupole-induced precession is heavily suppressed by the 1PN Schwarzschild rate. For S301 it is 3.25 $\times 10^{-3}$ times the Schwarzschild rate (Figure \ref{fig:8}(a)). For both S301 and S2, the quadrupole-induced precession rate is around 42\% of the 2PN Schwarzschild rate. 

The contribution to relativistic nodal precession arising from a uniform-density and Mestel-type disk with an extended mass distribution near the black hole is calculated. The disk mass has been taken as 1000$M_{\odot}$. Three cases have been considered. The disk radius being larger than the apocentre distance of S301 (embedded orbit), the disk radius is larger than or equal to the pericentre distance but smaller than or equal to the apocentre distance of S301 (crossing orbit), and the disk radius is smaller than the pericentre distance of S301 (interior quadrupole). It is found that a highly spinning black hole minimises the disk contribution for orbits with smaller pericentre distance. For the interior quadrupole, high black hole spin and a small disk radius ( $R_{disk}$ $\ll$ $r_p$)weaken the disk signal. We also find that lower black hole spin and wider pericentre distance weaken the spin signal in the case of embedded and crossing orbits. A lower black hole spin and a larger disk size ($R_{disk}$ $\gg$ $r_p$) also reduce the spin signal.

Disk contributions to nodal precession are of the same order for stars having comparable apocentre distances. A joint analysis of S301 with the other three stars, S2, S38 and S55, has been performed to extract the relativistic nodal precession signal of S301. We find that disk contributions of S301, S2, S38 and S55 are of the same order for embedded or crossing orbits and the interior quadrupole (see Table \ref{Table1} and Table \ref{Table2}). This is true for both uniform and Mestel disks. However, contributions from the interior quadrupole vary among these stars if the disk is of uniform density (Table \ref{Table1}). For a Mestel disk, these contributions are again of the same order (Table \ref{Table2}). In the case of an interior quadrupole produced by a uniform disk, the disk contribution from any star (*) produces an additional signal $\left(\frac{R_{disk}}{r_{p*}(1+e_*)}\right)^2$. This is uncertain by a factor of the disk radius. This makes it challenging to extract the relativistic nodal precession signal. This challenge is absent in the case of the Mestel disk, where disk contributions are of the same order among stars for both embedded/crossing orbits and the interior quadrupole. 

Variation of spin detection significance ($\sigma$ ) has been studied with respect to the number of astrometric observations ($N_{obs}$)and time ($T_{years}$) of observations in such campaigns. The significance maps demonstrate that the detectability of the spin of the GC black hole strongly depends on the black hole spin, astrometric accuracy of detectors and observational time baseline. The $\sigma$ contours for astrometric accuracies of 10$\mu as$ and 100$\mu as$ are shown in Figure \ref{fig:10} as we increase the black hole spin from 0.1 to 1.0. With an instrument having an astrometric accuracy of 10$\mu as$, we find that 4 - 5 $\sigma$ spin detection is possible within a decade and with a few campaigns if the black hole is maximally spinning (top right panel in Figure \ref{fig:10}). The significance goes down to 2-3$\sigma$ for a moderate black hole spin of $\chi$ = 0.5. For astrometric accuracy of 100$\mu as$, one can expect 1-2 $\sigma$ spin detection with a few campaigns within around two decades (bottom right panel of Figure \ref{fig:10}).  Interestingly, the nearly identical significance distributions obtained for spin $\chi$ = 0.5 at 10$\mu as$ accuracy and $\chi$ = 1.0 at100$\mu as$ accuracy indicate that a tenfold improvement in astrometric accuracy can compensate for a tenfold reduction in spin. These findings highlight the importance of long-term, high-precision astrometric monitoring in constraining the spin of the GC black hole, particularly if it is a slowly rotating black hole. Number of observations and campaign time required to decipher a given minimum bound of black hole spin are generated for the two astrometric accuracies (see Figure \ref{fig:11}). It is found that S301 will be able to decipher higher side of spin bound ($\chi$ $\sim$ 1) with a few hundred observations within a time scale not much greater than a decade if astrometric accuracy of 10$\mu as$ is achieved. However, the number of observations goes up for lower sides of the spin bound ( $\chi$ $\ge$ 0.1, 0.5) if the campaign duration is restricted to one or two decades.

We investigate if physically motivated dark matter distributions can interfere with relativistic precession of S301’s orbit. Distributions of non-self-annihilating and self-annihilating dark matter are considered for dark matter-induced precession of the orbit. In both cases, the dark matter-induced precession dominates only for wider orbits such as that of S2. For self-annihilating dark matter, the effect is extremely tiny in all orbital sizes (see Figure \ref{fig:13}). However, for S301’s orbit the non-self -annihilating dark matter can induce a precession rate of 2$\mu as yr^{-1}$ (see Figure \ref {fig:12}). The ratios of the dark matter-induced precession rate to the Schwarzschild, LT apsidal and quadrupolar precession rates are displayed in Table \ref{Table3}. We see that dark matter-induced precession is suppressed by the Schwarzschild precession for both types of dark matter. However, both LT apsidal precession ($\dot\theta_{\chi}$) and quadrupolar precession ($\dot\theta_{\chi^2}$)are likely to be swamped by effect of non-self-annihilating dark matter. This makes it challenging to extract the spin and quadrupole of the black hole, which is essential for testing the black hole “no-hair” theorem.

Even after extracting the spin of the black hole, challenges in testing the “no - hair” theorem can arise from a spacetime quadrupole contributed by a torus of dark mass near the black hole, with spacetime being non-Kerr and tidal charge induced by hidden higher dimensions of space.  

(a) Dark mass quadrupole

We take the assumption that the dark mass distribution near the GC black hole produces a fractional contribution to the spacetime quadrupole ($\delta q_2/q_2$)of the same order of magnitude as that of the stellar mass profile. This allows us to estimate the amount of dark mass to be present at a given location (R). For a given spin, we estimate the dark mass to black hole mass ratio ($m_{DM}/M_{BH}$)at different locations of the spike matter for $\frac{\delta q_2}{q_2}= 10^{-5} - 1$, which is the stellar contribution. For  $\frac{\delta q_2}{q_2}= 1$, the amount of dark mass near the inner boundary of the distribution required to produce a stellar-type quadrupole perturbation is around $10^{-4}$ times the black hole's mass for the lowest black hole spin (see panel (a) of Figure \ref{fig:14}). It is around 400$M_{\odot}$ . This amount increases by two orders of magnitude if the black hole is maximally spinning. For the smallest $\frac{\delta q_2}{q_2}$, this amount reduces by six orders of magnitude for each black hole spin. If the location of the dark mass is far away from the inner boundary, the amount required reduces to ($10^{-21}$ - $10^{-19}$)$M_{BH}$, which is $(10^{-15}- 10^{-13})$$M_{\odot}$ for the smallest quadrupolar perturbation. This is an interesting mass range for Primordial Black Holes. If one relaxes our assumption and considers stellar perturbation more prominent compared to dark mass perturbation, the amount of dark mass required for the purpose further goes down.

 (b) Non-Kerr spacetime
 
The spacetime geometry near the GC black hole may have deviations from Kerr geometry. Quasi -Kerr geometry, parameterised by the parameter $\epsilon$ (prolate geometry for $\epsilon$ < 0 and oblate geometry for $\epsilon$ > 0), is a strong tool for testing the black hole “no-hair” theorem. It gives an independent spacetime quadrupole. We consider the range $\epsilon$ = [-0.5, +0.5], aligning with the black hole shadow studies used to test the theorem.  The quadrupolar precession of S301 is shown in Figure \ref{fig:15} for Kerr spacetime and prolate and oblate quasi-Kerr spacetime. We find that quadrupolar precession of the orbit of S301 lies above and below the Kerr value depending on whether spacetime is oblate or prolate (also depicted through the orbits in Figure \ref{fig:16}. Therefore, it creates a problem in extracting the quadrupole signal of the black hole through precession measurements and hence in testing the “no-hair” theorem.

 (c) Influence of higher dimensions
 
Hidden extra dimensions of space induce tidal charge in the Kerr metric of the four-dimensional braneworld black hole. The variation of the inner and outer horizons of a Kerr black hole with a change in tidal charge up to the critical value is shown in Figure \ref{fig:17}. Figure \ref{fig:18} shows a two-dimensional projection of the horizon size drawn for different choices of the tidal charge. A negative tidal charge increases the horizon size. Table \ref{Table4} shows the deviation of the horizon length from the Kerr predictions at a given spin for both negative and positive tidal charge. It is found that the deviation from the Kerr horizon increases (or decreases) with an increase in spin, but decreases (or increases)with the increase in tidal charge. Also, a higher spin value restricts a positive value of tidal charge. Thus, different combinations of spin and the tidal charge could produce similar horizon radii. Effect of spin can, therefore, be mimicked by the effect of tidal charge. This means that tidal charge may produce important confusion for the test of the “no - hair” theorem.

\section{Conclusions}
 \label{sec:7}
 We conclude with the following remarks. The compact and high-eccentricity orbit of S301 brings us new hope and challenges in testing general relativity and the black hole “no - hair” theorem. We look forward to astrometric campaigns with an accuracy of around 10$\mu as$ which can decipher the spin of the GC black hole with a significance of at least 4 $\sigma$ within the period of a decade. We take careful note of new challenges even after extracting the black hole spin. Perturbers which need careful attention include a disk of unknown matter near the black hole, a torus of dark mass, producing a quadrupole comparable to that produced by a known stellar distribution, deviation from Kerr geometry and influence of hidden extra dimensions of space. Dark matter producing an appreciable quadrupole perturbation has mass in the wide range of tens of thousands of solar masses down to sub solar mass Primordial Black Holes. S301 has given us an opportunity to explore serious modelling or theoretical scenarios for unknown matter distributions near the black hole and spacetime geometry.

\section*{Acknowledgements}
The research of P. C. Lalremruati and N. Malsawmtluangi is funded by the Anusandhan National Research Foundation (ANRF), Government of India, through Research Associateship under Grant No. ANRF/IRG/2024/000836/PS.%%%%%%%%%%%%%%%%%%%%%%%%%%%%%%%%%%%%%%%%%%%%%%%%%%
\section*{Data Availability}

All data underlying the results of this study are provided in the figures and tables presented in this article.


\bibliographystyle{mnras}
\bibliography{ruati} % if your bibtex file is called example.bib

%\begin{thebibliography}{99}
%\end{thebibliography}

%%%%%%%%%%%%%%%%%%%%%%%%%%%%%%%%%%%%%%%%%%%%%%%%%%

%%%%%%%%%%%%%%%%% APPENDICES %%%%%%%%%%%%%%%%%%%%%

%\appendix



%%%%%%%%%%%%%%%%%%%%%%%%%%%%%%%%%%%%%%%%%%%%%%%%%%

% Don't change these lines
\bsp	% typesetting comment
\label{lastpage}
\end{document}